\documentclass[11pt]{article}
\usepackage[utf8]{inputenc}
\usepackage[T1]{fontenc}
\usepackage{lmodern,textcomp,amssymb}
\usepackage[margin=1in]{geometry}
\usepackage[authoryear,round]{natbib}
\usepackage{booktabs,array,graphicx,enumitem,listings,xcolor,hyperref,xurl,float,caption,tikz,chngcntr}
\hypersetup{colorlinks=true,linkcolor=blue!50!black,citecolor=blue!50!black,urlcolor=blue!50!black}\usetikzlibrary{positioning,arrows.meta,calc}
\title{\textit{IDS-LLMBench}: Benchmarking Different Large Language Models for Network Intrusion Detection}
\author{Mustafa Abdallah\\ School of Applied and Creative Computing\\Purdue University\\\texttt{abdalla0@purdue.edu}}
\date{}
\begin{document}
\maketitle

\begin{abstract}

 Classical machine-learning approaches to network intrusion detection offer limited adaptability and interpretability, motivating growing interest in large language models (LLMs) for protecting modern networks. However, evidence supporting LLMs remains limited, as existing studies typically evaluate a single model with one prompt, focus primarily on accuracy, and overlook strong classical baselines, statistical significance tests, failed requests, and the influence of provided examples. Without such evidence, practitioners cannot tell which LLM to choose, how to prompt it, or what it adds over a classical classifier. In this work, we develop \textit{IDS-LLMBench}, a controlled benchmark of 21 different open-weight LLMs for binary intrusion detection on the recent IDS2025 benchmark dataset. Each model is evaluated in three prompting modes (zero-shot, few-shot with 10 fixed examples, and retrieval of the 8 nearest labeled flows) on 1,009 test flows. We also compare the LLMs against random forest and k-nearest-neighbour baselines. We perform different tests, including exact McNemar statistical significance tests, a 909-flow held-out check, a few-shot example-draw ablation, a leave-one-attack-family-out test and a controlled latency measurement. The experiments show that retrieval achieves the highest accuracy across all models, with Gemma4:26b-a4b reaching 0.966. However, 13 of the 21 retrieval runs are statistically indistinguishable from one-nearest-neighbor (0.957), none significantly outperforms it, and all 21 perform significantly worse than random forest (0.988). The experiments also show that few-shot accuracy depends strongly on which examples are drawn and that the best few-shot model changes with the draw. For an attack family absent from the pool, retrieval performs comparably to kNN (mean recall of 0.11), while few-shot learning maintains partial, model-dependent recall (0.63–0.71) at the cost of increased false alarms. In a controlled timing run in retrieval mode, the median time per request is 0.28 to 3.85 s for non-reasoning models and 1.6 to 19.8 s for reasoning models, and the most accurate retrieval model (Gemma4:26b-a4b) is also the fastest.  We release the code along with splits and prompts for the community to reproduce the benchmark and to build on it with new models and datasets. 
\end{abstract}


\section{Introduction}\label{sec:1}
Network intrusion detection systems (IDSs) monitor network traffic to identify malicious activity and constitute a basic layer of defence for modern networks \citep{buczak2016,ferrag2020}. Signature-based IDSs cannot detect attacks that do not match a stored signature, anomaly detectors must define normal traffic in networks whose behaviour changes over time, and machine-learning (ML) IDSs depend on the distribution of their training data and provide limited explanation of their alerts \citep{idsagent2025,yang2025}.

Large language models (LLMs) have recently been proposed to address these limitations. LLM-based IDSs employ an LLM as a detector, as an explainer or as the controller of a detection workflow \citep{yang2025}; agent-style systems combine an LLM with classifiers, retrieved knowledge and memory (IDS-Agent); and continuous-learning frameworks use language-model backbones to flag previously unknown traffic \citep{adjewa2025}. Although these works demonstrate that LLMs can be applied to intrusion detection, they do not quantify the gain of an LLM over a classical classifier trained on the same flows, the dependence of the result on the choice of model and prompting mode, or the statistical reliability of the reported accuracy. Moreover, the existing evidence is limited in four respects. First, most studies evaluate one or a few models with a single prompt. Second, accuracy is frequently the only reported metric, although a model that labels every flow as an attack obtains about 0.5 on a balanced test set. Third, strong classical baselines (a random forest, nearest neighbours) and significance tests are usually absent. Fourth, failed requests, the choice of in-context examples and unseen attack families are rarely examined. General LLM benchmarks do not close this gap because they do not capture the operational requirements of security tasks, as also argued for cyber threat intelligence by CTIBench \citep{alam2024}.

Moreover, no model is uniformly better than all other models across prompting modes. For example, from our experiments (see Table~\ref{tab:Table4}), Qwen2.5:72b obtains the highest few-shot and zero-shot accuracy (0.839 and 0.795), whereas Gemma4:26b-a4b obtains the highest retrieval accuracy (0.966), and the best few-shot model changes with the draw of the ten examples (Section~\ref{sec:5.5}). A naïve approach to select an LLM for a deployment would be to evaluate every available model in every prompting mode on the target traffic. However, this approach is costly in practice because each evaluation requires one request per flow, and the median latency per request typically ranges from 0.3 s to 19.8 s across the models in our controlled measurement (Section~\ref{sec:5.7}).

In this work, we formulate the evaluation of LLMs for network intrusion detection as a controlled benchmarking problem: given a network flow described by 37 CICFlowMeter-style features, each LLM must label the flow as Normal or Attack, and the quality of its labels must be measured against classical classifiers on identical data splits. We emphasize that this problem has several characteristics that distinguish it from the evaluation of conventional ML detectors. First, the LLMs differ in size, architecture and training, and their accuracy and false-alarm rates differ widely (Table~\ref{tab:Table3}), so that a meaningful comparison requires a large and diverse set of models. Second, the answer of an LLM depends on how it is prompted, that is, on whether it receives no examples, a fixed set of labeled examples or the nearest labeled flows, and on which examples it receives. Third, the test set contains 1,009 flows, so that differences of about 0.01 in accuracy lie within the 95\% confidence interval of a single result, which makes significance tests and an explicit treatment of failed requests necessary for a reliable ranking. Fourth, a detector is useful in practice only if it also recognizes attack families that are absent from its labeled data, which cannot be observed on a random test split. These challenges motivate the design of our benchmark.

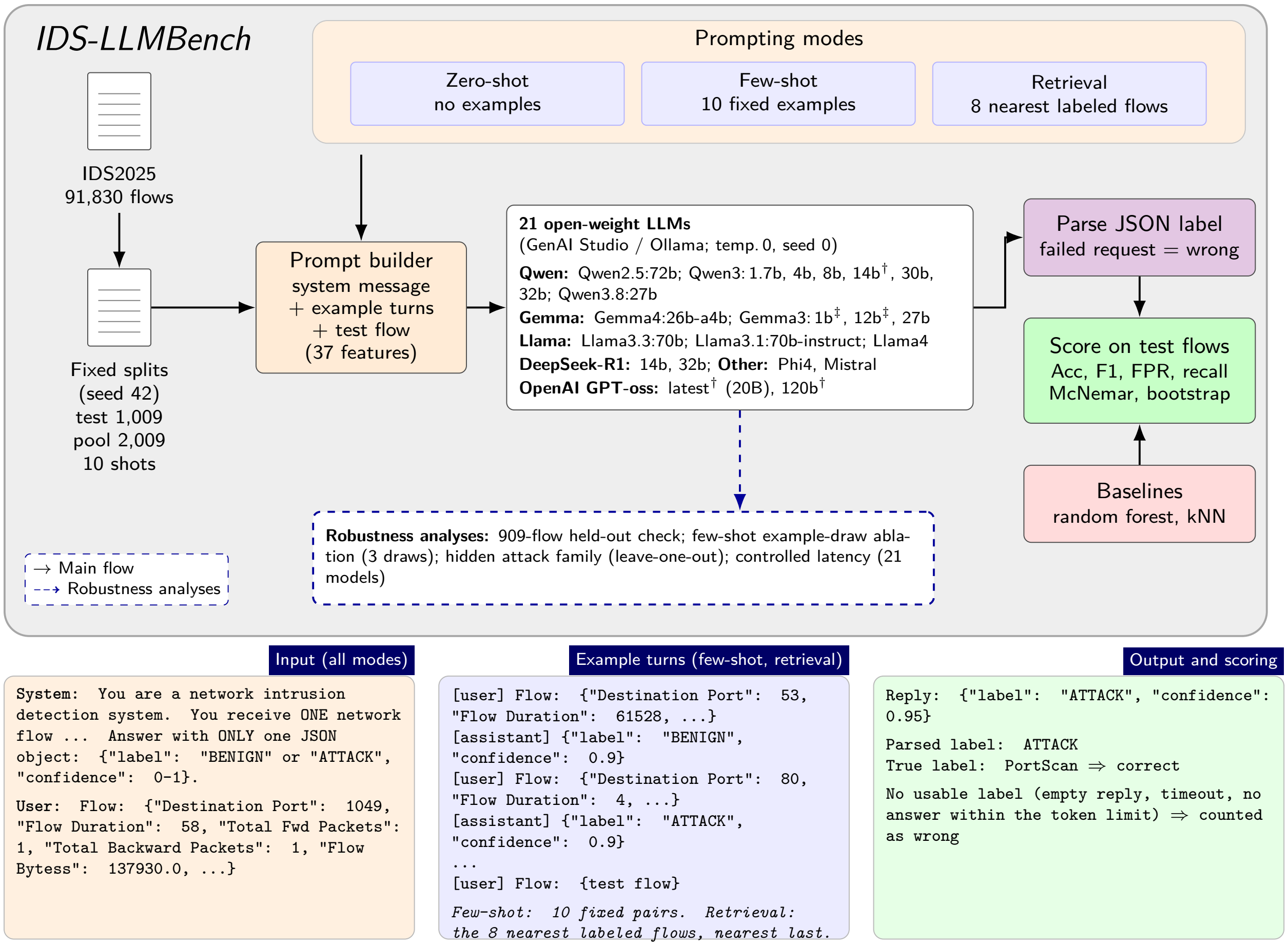
\begin{figure}[t]
\centering
\resizebox{\linewidth}{!}{%
\begin{tikzpicture}[font=\sffamily\fontsize{9}{11}\selectfont, >=Latex,
  panel/.style={draw=gray!70, thick, rounded corners=10pt, fill=gray!13},
  tool/.style={draw=blue!30, rounded corners=2pt, fill=blue!8, font=\sffamily\fontsize{8}{9.5}\selectfont, align=center, minimum height=9mm, inner sep=2pt},
  pbox/.style={draw=black!70, rounded corners=3pt, align=center, inner sep=4pt},
  tab/.style={fill=blue!40!black, text=white, font=\sffamily\fontsize{7}{8.5}\selectfont, inner sep=2.5pt, anchor=south east},
  ex/.style={draw=gray!55, rounded corners=4pt, inner sep=5pt, anchor=north west},
  icon/.style={draw=black!70, fill=white, minimum width=0.9cm, minimum height=1.1cm, rounded corners=1pt},
  arr/.style={-{Latex[length=2.4mm]}, thick},
  darr/.style={-{Latex[length=2.4mm]}, thick, dashed, blue!60!black}]
\node[panel, minimum width=18cm, minimum height=9cm, anchor=south west] (P) at (0,0) {};
\node[font=\sffamily\fontsize{14}{17}\selectfont, anchor=north west] at (0.3,8.85) {\textit{IDS-LLMBench}};
\node[draw=gray!45, rounded corners=6pt, fill=orange!12, minimum width=13.3cm, minimum height=1.75cm, anchor=north west] (S) at (4.4,8.8) {};
\node[font=\sffamily\fontsize{9}{11}\selectfont, anchor=north] at (S.north) {Prompting modes};
\node[tool, minimum width=3.9cm] at (6.9,7.75) {Zero-shot\\no examples};
\node[tool, minimum width=3.9cm] at (11.05,7.75) {Few-shot\\10 fixed examples};
\node[tool, minimum width=3.9cm] at (15.2,7.75) {Retrieval\\8 nearest labeled flows};
\node[icon] (d1) at (1.65,7.5) {};
\foreach \y in {7.15,7.3,7.45,7.6,7.75} \draw[gray] (1.35,\y)--(1.95,\y);
\node[font=\sffamily\fontsize{8}{9.5}\selectfont, align=center, anchor=north] at (1.65,6.85) {IDS2025\\91{,}830 flows};
\node[icon] (d2) at (1.65,4.7) {};
\foreach \y in {4.35,4.5,4.65,4.8,4.95} \draw[gray] (1.35,\y)--(1.95,\y);
\node[font=\sffamily\fontsize{8}{9.5}\selectfont, align=center, anchor=north] at (1.65,4.05) {Fixed splits\\(seed 42)\\test 1{,}009\\pool 2{,}009\\10 shots};
\node[pbox, fill=orange!16, minimum width=3.0cm, minimum height=1.6cm, font=\sffamily\fontsize{9}{11}\selectfont] (pb) at (5.1,4.7) {Prompt builder\\[-1pt]\fontsize{8}{9.5}\selectfont system message\\[-2pt]\fontsize{8}{9.5}\selectfont + example turns\\[-2pt]\fontsize{8}{9.5}\selectfont + test flow\\[-2pt]\fontsize{8}{9.5}\selectfont (37 features)};
\node[pbox, fill=white, text width=6.3cm, align=left, font=\sffamily\fontsize{7}{8.5}\selectfont, inner sep=5pt] (llm) at (10.5,4.7) {\textbf{21 open-weight LLMs}\\(GenAI Studio / Ollama; temp.\,0, seed 0)\\[3pt]
\textbf{Qwen:} Qwen2.5:72b; Qwen3:\,1.7b, 4b, 8b, 14b$^\dagger$, 30b, 32b; Qwen3.8:27b\\[1pt]
\textbf{Gemma:} Gemma4:26b-a4b; Gemma3:\,1b$^\ddagger$, 12b$^\ddagger$, 27b\\[1pt]
\textbf{Llama:} Llama3.3:70b; Llama3.1:70b-instruct; Llama4\\[1pt]
\textbf{DeepSeek-R1:} 14b, 32b; \textbf{Other:} Phi4, Mistral\\[1pt]
\textbf{OpenAI GPT-oss:} latest$^\dagger$ (20B), 120b$^\dagger$};
\node[pbox, fill=violet!22, minimum width=3.3cm, minimum height=1.1cm] (parse) at (16.2,5.7) {Parse JSON label\\[-1pt]\fontsize{8}{9.5}\selectfont failed request = wrong};
\node[pbox, fill=green!22, minimum width=3.3cm, minimum height=1.5cm] (score) at (16.2,3.8) {Score on test flows\\[-1pt]\fontsize{8}{9.5}\selectfont Acc, F1, FPR, recall\\[-2pt]\fontsize{8}{9.5}\selectfont McNemar, bootstrap};
\node[pbox, fill=red!14, minimum width=3.3cm, minimum height=1.1cm] (base) at (16.2,1.9) {Baselines\\[-1pt]\fontsize{8}{9.5}\selectfont random forest, kNN};
\draw[arr] (1.65,6.05) -- (d2.north);
\draw[arr] (d2.east) -- (pb.west |- d2.east);
\draw[arr] (5.1,6.88) -- (pb.north);
\draw[arr] (pb.east) -- (llm.west);
\draw[arr] (llm.east) -- ++(0.45,0) |- (parse.west);
\draw[arr] (parse.south) -- (score.north);
\draw[arr] (base.north) -- (score.south);
\node[draw=blue!60!black, dashed, thick, rounded corners=3pt, fill=white, text width=8.5cm, align=left, font=\sffamily\fontsize{7}{8.5}\selectfont, inner xsep=5pt, inner ysep=7pt, anchor=south west] (an) at (4.4,0.45) {\textbf{Robustness analyses:} 909-flow held-out check; few-shot example-draw ablation (3 draws); hidden attack family (leave-one-out); controlled latency (21 models)};
\draw[darr] (llm.south) -- (llm.south |- an.north);
\node[align=left, font=\sffamily\fontsize{7}{8.5}\selectfont, anchor=south west, draw=blue!60!black, dashed, rounded corners=2pt, inner sep=3pt, fill=white] (leg) at (0.3,0.45) {\textcolor{black}{$\rightarrow$}\ Main flow\\\textcolor{blue!60!black}{$\dashrightarrow$}\ Robustness analyses};
\node[ex, fill=orange!12] (e1) at (0,-0.55) {\begin{minipage}[t][3.4cm]{5.5cm}\raggedright\ttfamily\fontsize{7}{8.5}\selectfont \textbf{System:} You are a network intrusion detection system. You receive ONE network flow \ldots{} Answer with ONLY one JSON object: \{"label": "BENIGN" or "ATTACK", "confidence": 0--1\}.\\[3pt]\textbf{User:} Flow: \{"Destination Port": 1049, "Flow Duration": 58, "Total Fwd Packets": 1, "Total Backward Packets": 1, "Flow Bytess": 137930.0, \ldots\}\end{minipage}};
\node[tab] at (e1.north east) {Input (all modes)};
\node[ex, fill=blue!8] (e2) at (6.2,-0.55) {\begin{minipage}[t][3.4cm]{5.5cm}\raggedright\ttfamily\fontsize{7}{8.5}\selectfont [user] Flow: \{"Destination Port": 53, "Flow Duration": 61528, \ldots\}\\{[assistant]} \{"label": "BENIGN", "confidence": 0.9\}\\{[user]} Flow: \{"Destination Port": 80, "Flow Duration": 4, \ldots\}\\{[assistant]} \{"label": "ATTACK", "confidence": 0.9\}\\\ldots\\{[user]} Flow: \{test flow\}\\[3pt]\textit{Few-shot: 10 fixed pairs. Retrieval: the 8 nearest labeled flows, nearest last.}\end{minipage}};
\node[tab] at (e2.north east) {Example turns (few-shot, retrieval)};
\node[ex, fill=green!10] (e3) at (12.4,-0.55) {\begin{minipage}[t][3.4cm]{5.5cm}\raggedright\ttfamily\fontsize{7}{8.5}\selectfont Reply: \{"label": "ATTACK", "confidence": 0.95\}\\[3pt]Parsed label: ATTACK\\True label: PortScan $\Rightarrow$ correct\\[3pt]No usable label (empty reply, timeout, no answer within the token limit) $\Rightarrow$ counted as wrong\end{minipage}};
\node[tab] at (e3.north east) {Output and scoring};
\end{tikzpicture}}
\caption{\textbf{Top} (framework of \textit{IDS-LLMBench}): every flow of the fixed test set is placed in a prompt in one of three modes, answered by each of 21 LLMs, parsed (a failed request counts as wrong) and scored against random forest and kNN baselines; the dashed box lists the robustness analyses of Section~\ref{sec:5}. $^\dagger$ reference model outside the selection rule; $^\ddagger$ run on Colab with Ollama. \textbf{Bottom} (an example): the system message and a PortScan flow, the example turns that few-shot and retrieval prepend, and the parsed reply (real IDS2025 flows, five of the 37 features shown).}
\label{fig:overview}
\end{figure}

\textbf{Our Solution.} To address these challenges, we propose \textit{IDS-LLMBench}, a benchmark that compares 21 open-weight LLMs in three prompting modes on the same 1,009 test flows: zero-shot, few-shot with 10 fixed labeled examples, and retrieval, in which the 8 labeled flows nearest to the query are shown in the prompt. Every LLM is compared with a random forest and with one- and eight-nearest-neighbour classifiers on identical splits, using exact McNemar tests with Holm correction, and failed requests are scored as errors. Figure~\ref{fig:overview} shows the main components of the benchmark and their interactions. Beyond the main comparison, we perform five robustness studies: a 909-flow held-out set, an analysis of shared hard flows and majority voting, a few-shot example-draw ablation, a leave-one-attack-family-out test and a controlled latency measurement.

 The experiments show that retrieval is the best prompting mode across all models, achieving a maximum accuracy of 0.966 (Gemma4:26b-a4b). Of the 21 retrieval runs, 13 are statistically indistinguishable from one-nearest-neighbour (0.957), none significantly outperforms it, and all perform worse than random forest (0.988). Few-shot accuracy varies substantially across three example draws, with ranges of 0.03 to 0.16. For an attack family absent from the labeled pool, retrieval drops to the kNN level (mean recall 0.11), while few-shot retains partial, model-dependent recall (0.63–0.71) at the cost of increased false alarms. This shows that, on IDS2025, LLMs in retrieval mode are as accurate as a nearest-neighbour classifier but not more accurate, and that the choice of the prompting mode and of the examples can change the accuracy of a model by more than the difference between models. 
To facilitate reproducible research and future comparisons, we publicly release the benchmark data splits, prompts, and scripts, along with a split hash and test-set fingerprint to enable exact replication of our results. The link of the repository is given at  \url{https://github.com/MustafaAbdallah0/IDS-LLMBench-Benchmarking-Different-Large-Language-Models-for-Network-Intrusion-Detection}.

\noindent \textbf{Summary of Main Contributions.} The key contributions of this work are as follows:

\begin{enumerate}[leftmargin=*,nosep]
\item \textbf{Benchmark Design:} We build \textit{IDS-LLMBench}, a statistically tested benchmark of 21 open-weight LLMs in three prompting modes against random forest and kNN baselines on IDS2025, with exact McNemar tests, Holm correction, and failed requests scored as errors.

\item \textbf{Comparison of the Three Prompting Modes:} We compare zero-shot, few-shot, and retrieval prompting on the same 1,009 flows and show that retrieval is the best mode for every model (best accuracy 0.966, against 0.839 for few-shot and 0.795 for zero-shot), whereas few-shot accuracy depends strongly on which examples are drawn.

\item \textbf{Retrieval Versus Classical Baselines:} We show that retrieval-based prompting is the best mode for every model and ties one-nearest-neighbour for 13 of 21 models, whereas no LLM is significantly better than it and none exceeds the random forest (0.988). 
\item \textbf{Characterization of Model Errors:} We characterise the errors of the models, namely the collapse to a constant answer, excessive false alarms, low recall for specific attack types, and four benign flows that all 21 models misclassify.
\item \textbf{Sensitivity to Few-shot Examples:} We show that few-shot accuracy depends strongly on which examples are drawn (ranges of 0.03 to 0.16 across three draws for five models). We inspect the drawn examples to explain this difference.
\item \textbf{Unseen Attack Families:} We propose a leave-one-family-out protocol and show that retrieval degrades to the kNN level on an unseen family, whereas few-shot retains partial, model-dependent recall that does not depend on the family names in the instruction.
\end{enumerate}

The remainder of this paper is organized as follows. Section~\ref{sec:2} reviews related work. Section~\ref{sec:3} describes the benchmark. Section~\ref{sec:4} presents the experimental setup and the main results. Section~\ref{sec:5} gives the detailed results and discussion. Sections~\ref{sec:6} and~\ref{sec:7} discuss ethical concerns and limitations. Finally,  Section~\ref{sec:8} concludes our work and presents future directions.

\section{Related Work}\label{sec:2}
\textbf{Conventional and ML-based intrusion detection.} IDSs are usually divided into signature-based systems, which match known attack patterns, and anomaly-based systems, which flag deviations from normal behaviour \citep{buczak2016}. ML-based IDSs learn attack patterns from labeled flows with classifiers such as random forests \citep{breiman2001}, support vector machines and deep networks, and public flow datasets such as CICIDS-style collections are the standard test bed \citep{sharafaldin2018,ferrag2020}. Their limits are well known: a fixed label space, dependence on the training distribution, difficulty with attacks absent from training, and little explanation of an alert \citep{adjewa2025,idsagent2025}. We use a random forest and nearest-neighbour classifiers as the reference points for every LLM result.

\begin{table*}[t]\centering\footnotesize
\caption{Comparison of our work with prior LLM-based intrusion detection studies (datasets, LLMs, how the LLM is used, and the classical baselines compared). A dash means that the item does not apply.}\label{tab:related}
\renewcommand{\arraystretch}{1.15}
\begin{tabular}{@{}>{\raggedright\arraybackslash}p{2.1cm}>{\raggedright\arraybackslash}p{2.6cm}>{\raggedright\arraybackslash}p{3.3cm}>{\raggedright\arraybackslash}p{3.6cm}>{\raggedright\arraybackslash}p{2.9cm}@{}}
\toprule
Paper & Dataset & LLMs & Use of the LLM & Classical baselines \\
\midrule
Our work & IDS2025 (91,830 flows, binary labels) & 21 open-weight LLMs (Qwen, Gemma, Llama, DeepSeek-R1, Phi4, Mistral, GPT-oss) & Prompting only, no training: zero-shot, few-shot and retrieval & Random forest, kNN \\
\addlinespace
IDS-Agent \citep{idsagent2025} & ACI-IoT'23, CIC-IoT 2023 & GPT-3.5 Turbo, GPT-4o-mini, GPT-4o & Agent that calls six ML classifiers and retrieves memory and knowledge & GPT-4o with in-context examples; random forest; majority vote of six ML classifiers \\
\addlinespace
\citet{saura2026} & CIC-IDS-2017 (non-IID federated setting with two organizations) & Zysec-7B, Llama-3.1-8B-Instruct, Ministral-8B-Instruct, Gemma-2-9B-Instruct & Re-evaluates low-confidence alerts of a federated model, with threat intelligence and a federated retrieval store & XGBoost, random forest \\
\addlinespace
\citet{nwafor2024} & CIC-IoT-2023 (7 classes) & GPT-3.5, fine-tuned & Fine-tuning; embedding similarity & Random forest, gradient boosting \\
\addlinespace
\citet{adjewa2025} & CSE-CIC-IDS2018 (down-sampled) & BERT, first four layers, fine-tuned & Fine-tuned encoder for detection, with a Gaussian mixture model to find unseen attacks & None reported \\
\addlinespace
\citet{yang2025} & --- & --- & Survey of LLMs as detectors, explainers and controllers & --- \\
\bottomrule
\end{tabular}
\end{table*}

\textbf{LLMs for intrusion detection.} \citet{yang2025} survey LLMs for network intrusion detection and describe three roles for them in the NIDS pipeline (processors, detectors and explainers), an LLM-centred controller that coordinates tools, and open challenges such as false positives, computational cost and the privacy of analysed traffic. \citet{idsagent2025} is an LLM agent that calls several ML classifiers, retrieves attack knowledge and memory, and aggregates the results; it reports F1 scores of 0.97 on ACI-IoT'23 and 0.75 on CIC-IoT'23 and a recall of 0.61 on zero-day attacks, and it compares against a GPT-4-based method with in-context learning \citep[][as reported there]{zhang2024}. \citet{adjewa2025} build a continuous detection framework on a transformer encoder, with a Gaussian mixture model to find unseen attack types, reporting 95.6\% accuracy with unknown types included. These systems evaluate one design on one or two datasets. We ask a different question: for a plain prompting interface, how do many off-the-shelf LLMs compare with each other and with classical classifiers, and how stable are the answers?

\textbf{Evaluating LLMs in cybersecurity.} General benchmarks such as GLUE, MMLU and HELM measure general language understanding and do not capture applied security tasks \citep{wang2019,hendrycks2021,liang2023}. In cybersecurity, CTIBench \citep{alam2024} evaluates five LLMs zero-shot on cyber threat intelligence tasks (multiple-choice knowledge, CVE-to-CWE mapping, CVSS prediction, ATT\&CK technique extraction and threat-actor attribution), and other benchmarks target insecure code generation or memorisation of security knowledge \citep{bhatt2023}. None of them targets detection on network traffic. Our benchmark follows the CTIBench design of fixed tasks, explicit prompts and a per-task analysis, and adds what a detection task needs: classical baselines, three prompting modes, significance tests, robustness checks, an unseen-family protocol and inference cost.

\textbf{Research Gap and Our Contributions.} In summary, existing LLM-based IDSs are typically evaluated using one or a few models and a single prompting strategy. Evaluations often focus on accuracy or F1, without classical baselines trained on the same flows, significance tests, failed-request analysis, or assessments of sensitivity to in-context examples and unseen attack families. Moreover, general and cybersecurity LLM benchmarks do not specifically target network traffic detection. As Table~\ref{tab:related} shows, no prior study compares prompting modes across many open-weight LLMs. This work addresses these gaps through a controlled benchmark of 21 open-weight LLMs across three prompting modes. It compares their performance with random forest and nearest-neighbour baselines using identical data splits, exact significance tests, example-draw ablations, a leave-one-family-out protocol, and latency measurements. Together, these analyses quantify the benefits of LLMs over classical classifiers and the reliability of those benefits.

\section{IDS-LLMBench: A Benchmark for LLM-based Network Intrusion Detection}\label{sec:3}
IDS-LLMBench fixes the task, the data splits, the prompts, the models and the baselines, so that every result in this paper comes from the same 1,009 test flows. Figure~\ref{fig:overview} shows the pipeline: a flow is turned into a prompt in one of three modes, sent to an LLM, parsed into a label, and scored against the same flows labeled by classical baselines.

\subsection{Task and data}\label{sec:3.1}
The task is binary: given one network flow, answer Normal (benign) or Attack. We use IDS2025~\cite{panigrahi2025ids2025}, a CICFlowMeter-style flow dataset with 91,830 flows, 79 numeric features and a label column (newLabel). Besides Normal, it has six attack families: DoS/DDoS, PortScan, Brute Force, Web Attack, Botnet ARES and Infiltration. The model sees 37 of the features (durations and inter-arrival times in microseconds, packet and byte counts, flag counts, window sizes); Source Port is dropped because it is an ephemeral port rather than a behaviour signal. The full feature list is in Table~\ref{tab:TableA1} (Appendix~\ref{app:A}).

\subsection{Splits}\label{sec:3.2}
Splits are drawn once with seed 42 and shared by all models and modes (Table~\ref{tab:Table1}). The test set has 1,009 flows (500 Normal, 509 attacks); a model that always answers Attack scores 0.504 and one that always answers Normal scores 0.496. The labeled pool (2,009 flows) feeds retrieval and the pool-trained baselines, and 10 fixed flows serve as few-shot examples. 

\begin{table}[H]\centering\footnotesize
\caption{Data splits (seed 42); the 1,009-flow test set is balanced, with 500 Normal and 509 attack flows}\label{tab:Table1}
\begin{tabular}{>{\raggedright\arraybackslash}p{\dimexpr(\linewidth-6\tabcolsep)*333/1000\relax}>{\raggedright\arraybackslash}p{\dimexpr(\linewidth-6\tabcolsep)*182/1000\relax}>{\raggedright\arraybackslash}p{\dimexpr(\linewidth-6\tabcolsep)*486/1000\relax}}
\toprule
Split & Flows & Content \\
\midrule
Test & 1,009 & 500 Normal; DoS/DDoS 199, PortScan 194, Brute Force 78, Web Attack 16, Botnet ARES 14, Infiltration 8 \\
Retrieval pool & 2,009 & labeled flows searched in retrieval mode and used by the pool-trained baselines \\
Few-shot examples & 10 & 4 Normal and 1 flow of each attack family, fixed\\ 
\bottomrule
\end{tabular}
\end{table}

\noindent For reproducibility, the MD5 of data/splits.csv is 78667bfc1ab26a9d2c4d1c7128224aee, and the MD5 prefix of the sorted (flow id, label) pairs of the test set is 0f37b0978263; both were identical in every result file.


\subsection{Prompting modes}\label{sec:3.3}
All modes use the same system message (below) and ask for one JSON object with a label and a confidence. A flow is given as a JSON object of its 37 feature values. The three modes differ only in the examples shown before the flow to classify; examples are given as earlier user and assistant turns of the chat. Few-shot and retrieval prompting are forms of in-context learning \citep{brown2020}: the model is not trained, and it can only imitate the labeled examples placed in its prompt. They differ in how the examples are chosen. Few-shot uses one fixed set for every flow, while retrieval selects examples similar to each test flow \citep{liu2022}. Earlier LLM-based intrusion detection work also uses in-context examples \citep{zhang2024}.

\begin{lstlisting}
You are a network intrusion detection system. You receive ONE network flow described by
CICFlowMeter features (durations and inter-arrival times are in microseconds; lengths in
bytes). Decide whether the flow is BENIGN or an ATTACK (for example DoS/DDoS, port scan,
brute force, web attack, botnet, infiltration). Answer with ONLY one JSON object, no other
text: {"label": "BENIGN" or "ATTACK", "confidence": a number between 0 and 1}
\end{lstlisting}

\begin{itemize}[leftmargin=*,nosep]
\item \textbf{Zero-shot:} no examples.
\item \textbf{Few-shot:} the same 10 labeled examples for every flow (4 Normal flows and 6 attack flows, one from each of the six attack families: DoS/DDoS, PortScan, Brute Force, Web Attack, Botnet ARES and Infiltration, in shuffled order). Each example carries only a binary label, Normal or Attack, never the name of its attack family.

\item \textbf{Retrieval:} for each flow, the 8 nearest labeled flows in the pool (Euclidean distance on log-transformed, standardised features), shown as examples with binary labels.
\end{itemize}

We set the temperature to 0 and the seed to 0. The token limit is 200 for non-reasoning models and 8,192 for reasoning models, whose thinking text is stripped before parsing. A request that returns no usable label (an empty reply, a timeout, no final answer within the limit) is counted as a wrong answer, so a model's accuracy is never inflated by dropped requests.

\textbf{Chat Structure.} All modes use the system message shown above and the chat structure below (taken from bench.py). Feature values are shortened to a few of the 37 features; \texttt{...} stands for the rest. In few-shot and retrieval mode, each labeled flow is one user turn (\texttt{Flow: \{json\}}) followed by one assistant turn with the label and a fixed confidence of 0.9; the test flow is the last user turn. Assistant turns never contain an attack-family name. Zero-shot has no example turns.

\begin{lstlisting}
[system]    <system message shown above>
[user]      Flow: {"Destination Port": 53, "Flow Duration": 61528, "Total Fwd Packets": 2, ...}
[assistant] {"label": "BENIGN", "confidence": 0.9}
[user]      Flow: {"Destination Port": 80, "Flow Duration": 4, "Total Fwd Packets": 3, ...}
[assistant] {"label": "ATTACK", "confidence": 0.9}
...         (more example pairs)
[user]      Flow: {test flow}
\end{lstlisting}

\textbf{Few-shot.} The pairs are the same 10 examples (4 Normal and 1 of each attack type, shuffled) for every test flow. Example of the message list, built from real IDS2025 flows: three of the 10 examples are shown (the actual set is shuffled once, so the order here is arbitrary), followed by a PortScan flow as the test flow. Each flow shows five of the 37 features, whereas the real prompt carries all 37 in each JSON object; Flow Bytess is the column name in the data file.

\begin{lstlisting}
[system]    You are a network intrusion detection system. You receive ONE network flow ... {"label": "BENIGN" or "ATTACK", "confidence": a number between 0 and 1}
[user]      Flow: {"Destination Port": 53, "Flow Duration": 61528, "Total Fwd Packets": 2, "Total Backward Packets": 2, "Flow Bytess": 4778.3, ...}
[assistant] {"label": "BENIGN", "confidence": 0.9}
[user]      Flow: {"Destination Port": 80, "Flow Duration": 4, "Total Fwd Packets": 3, "Total Backward Packets": 0, "Flow Bytess": 0, ...}
[assistant] {"label": "ATTACK", "confidence": 0.9}
[user]      Flow: {"Destination Port": 51755, "Flow Duration": 4, "Total Fwd Packets": 3, "Total Backward Packets": 0, "Flow Bytess": 7750000, ...}
[assistant] {"label": "BENIGN", "confidence": 0.9}
...         (7 more example pairs, in the same fixed order for every test flow)
[user]      Flow: {"Destination Port": 1049, "Flow Duration": 58, "Total Fwd Packets": 1, "Total Backward Packets": 1, "Flow Bytess": 137930.0, ...}
\end{lstlisting}

The model replies with one JSON object, for example \{``label'': ``ATTACK'', ``confidence'': 0.95\}. The confidence in the example turns is a fixed 0.9 and is not used in scoring.

\textbf{Retrieval.} The pairs consist of the eight labeled flows nearest to each test flow in the 2,009-flow pool. They are ordered so that the nearest neighbour appears last. Euclidean distance is computed using log1p-transformed and clipped features, standardized using the pool mean and standard deviation. The neighbours are selected separately for each test flow. As an example, consider a PortScan test flow from IDS2025, represented by five of the 37 features. Its nearest neighbours are predominantly labeled scans and are presented to the model as earlier conversation turns. These neighbours were retrieved from a pool constructed using the same procedure as ours. Thus, the example illustrates the retrieval process rather than the exact neighbours of a specific test flow in our test set.

\begin{lstlisting}
[system]    <system message shown above>
[user]      Flow: {"Destination Port": 1075, "Flow Duration": 68, "Total Fwd Packets": 1, "Total Backward Packets": 1, "Flow Bytess": 117650.0, ...}   <- 8th nearest
[assistant] {"label": "ATTACK", "confidence": 0.9}
...         (6 more pairs, from the 7th to the 2nd nearest)
[user]      Flow: {"Destination Port": 1069, "Flow Duration": 58, "Total Fwd Packets": 1, "Total Backward Packets": 1, "Flow Bytess": 137930.0, ...}   <- nearest
[assistant] {"label": "ATTACK", "confidence": 0.9}
[user]      Flow: {"Destination Port": 1049, "Flow Duration": 58, "Total Fwd Packets": 1, "Total Backward Packets": 1, "Flow Bytess": 137930.0, ...}   <- test flow
\end{lstlisting}

The label of each neighbour is the dataset label (ATTACK or BENIGN), so retrieval gives the model a local vote that it can copy. This is why retrieval-mode accuracy tracks kNN in Section~\ref{sec:5.1}, and why it fails when the family has no labeled neighbours (Section~\ref{sec:5.6}).

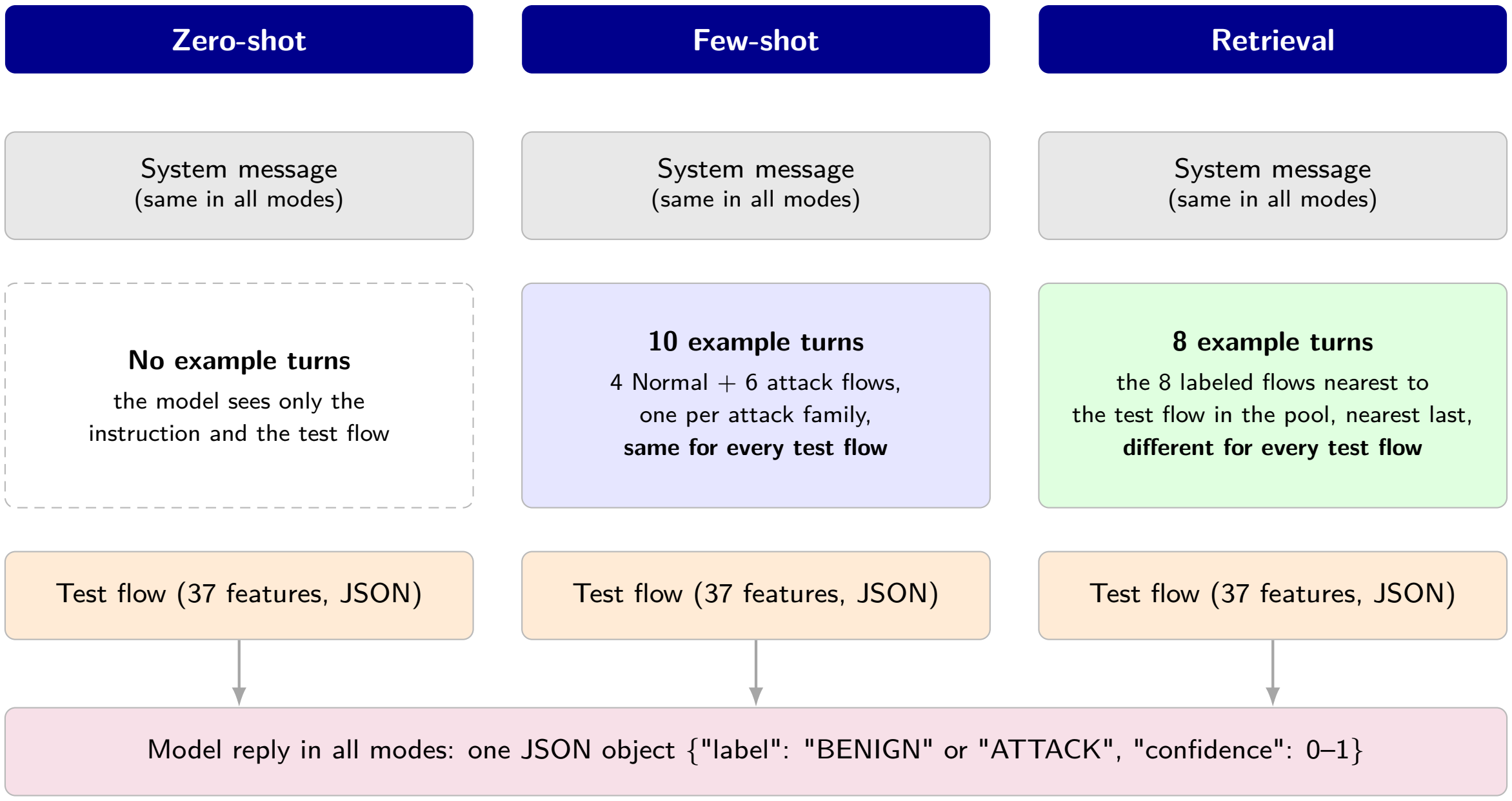
\begin{figure}[t]
\centering
\begin{tikzpicture}[x=1cm,y=1cm,font=\sffamily\fontsize{8}{9.5}\selectfont,
 col/.style={rounded corners=3pt,draw=gray!55,minimum width=4.8cm,align=center,inner sep=4pt},
 head/.style={rounded corners=3pt,fill=blue!55!black,text=white,minimum width=4.8cm,minimum height=0.7cm,align=center,font=\sffamily\fontsize{9}{11}\selectfont\bfseries},
 arr/.style={-{Latex[length=2mm]},thick,gray!70}]
\node[head] (h1) at (2.4,8.0) {Zero-shot};
\node[head] (h2) at (7.7,8.0) {Few-shot};
\node[head] (h3) at (13.0,8.0) {Retrieval};
\foreach \x/\n in {2.4/1,7.7/2,13.0/3}
  \node[col,fill=gray!18,minimum height=1.1cm] (s\n) at (\x,6.5) {System message\\[-1pt]\fontsize{7}{8}\selectfont (same in all modes)};
\node[col,densely dashed,fill=white,minimum height=2.3cm] (e1) at (2.4,4.35) {\textbf{No example turns}\\[2pt]\fontsize{7}{8}\selectfont the model sees only the\\\fontsize{7}{8}\selectfont instruction and the test flow};
\node[col,fill=blue!10,minimum height=2.3cm] (e2) at (7.7,4.35) {\textbf{10 example turns}\\[2pt]\fontsize{7}{8}\selectfont 4 Normal + 6 attack flows,\\\fontsize{7}{8}\selectfont one per attack family,\\\fontsize{7}{8}\selectfont \textbf{same for every test flow}};
\node[col,fill=green!12,minimum height=2.3cm] (e3) at (13.0,4.35) {\textbf{8 example turns}\\[2pt]\fontsize{7}{8}\selectfont the 8 labeled flows nearest to\\\fontsize{7}{8}\selectfont the test flow in the pool, nearest last,\\\fontsize{7}{8}\selectfont \textbf{different for every test flow}};
\foreach \x/\n in {2.4/1,7.7/2,13.0/3}
  \node[col,fill=orange!16,minimum height=0.9cm] (t\n) at (\x,2.3) {Test flow (37 features, JSON)};
\node[col,fill=purple!12,minimum width=15.4cm,minimum height=0.9cm] (r) at (7.7,0.7) {Model reply in all modes: one JSON object \{"label": "BENIGN" or "ATTACK", "confidence": 0--1\}};
\foreach \n in {1,2,3} \draw[arr] (t\n.south) -- (t\n |- r.north);
\end{tikzpicture}
\caption{The three prompting modes. All modes share the same system message, the same test flow and the same reply format; they differ only in the example turns placed between them: none (zero-shot), the same 10 fixed labeled flows for every test flow (few-shot), or the 8 labeled flows nearest to the test flow in the retrieval pool (retrieval). Examples carry only a binary label.}\label{fig:modes}
\end{figure}

The three modes differ only in the examples shown before the flow to classify (Figure~\ref{fig:modes}); examples are given as earlier user and assistant turns of the chat.

\subsection{Models}\label{sec:3.4}
We evaluate 21 open-weight LLMs served through Purdue GenAI Studio (two through Ollama on Colab). Eighteen were selected by a 100-flow screen, keeping every model whose retrieval accuracy on the screen was at least 0.90; three further models (marked \textdagger{}) were run for reference. The models come from the open-weight families most widely used in practice and in the research literature (Llama, Qwen, Gemma, DeepSeek-R1, Mistral, Phi and GPT-oss). They cover sizes from 1B to 120B parameters, dense and mixture-of-experts designs, and reasoning and non-reasoning variants, and all of them are available on the university platform used by our group. The screen is a random subset of the 1,009 test flows, so we also report results on the other 909 flows (Section~\ref{sec:5.5}).

\begin{table}[H]\centering\footnotesize
\caption{The 21 LLMs, which span model sizes from 1B to 120B parameters}\label{tab:Table2}
\begin{tabular}{>{\raggedright\arraybackslash}p{\dimexpr(\linewidth-4\tabcolsep)*353/1000\relax}>{\raggedright\arraybackslash}p{\dimexpr(\linewidth-4\tabcolsep)*647/1000\relax}}
\toprule
Family & Models \\
\midrule
Qwen & Qwen2.5:72b; Qwen3: 1.7b, 4b, 8b, 14b \textdagger{}, 30b, 32b; Qwen3.8:27b \\
Gemma & Gemma4:26b-a4b; Gemma3: 1b \textdaggerdbl{}, 12b \textdaggerdbl{}, 27b \\
Llama & Llama3.3:70b; Llama3.1:70b-instruct (4-bit); Llama4 \\
DeepSeek-R1 & DeepSeek-R1: 14b, 32b \\
OpenAI GPT-oss & GPT-oss:latest (\textdagger{} 20B build), GPT-oss:120b \textdagger{} \\
Other & Phi4; Mistral (7B v0.3) \\
\bottomrule
\end{tabular}
\par\smallskip{\footnotesize \textdagger{} = reference models outside the selection rule; \textdaggerdbl{} = run through Ollama on a free Colab T4 GPU, all others through GenAI Studio. Platform sizes and quantisation are not exposed by the API; we state only what the model tag gives (Llama3.1:70b-instruct-q4\_K\_M is 4-bit).} 
\end{table}

\subsection{Baselines}\label{sec:3.5}

We compare every LLM with four classical references that learn from labeled flows. They use no LLM and differ in how much labeled data they see and in how they decide:

\begin{itemize}[leftmargin=*,nosep]
\item \textbf{Random forest (full):} trained on the full labeled training data, which is far more labeled flows than any prompt can hold. It is the strongest reference.
\item \textbf{Random forest (pool):} trained only on the 2,009-flow retrieval pool, the same labeled flows that retrieval mode can search.
\item \textbf{kNN, $k=1$ and $k=8$:} each test flow gets the label of its nearest pool flow ($k=1$) or the majority label of its 8 nearest pool flows ($k=8$).
\end{itemize}

The kNN classifiers use the same features, the same distance and the same pool as retrieval mode, so retrieval mode and kNN see exactly the same neighbours. They differ only in the last step: kNN copies the neighbours' labels by a fixed rule, whereas in retrieval mode the LLM reads the labeled neighbours in its prompt and decides for itself. If an LLM in retrieval mode does no better than kNN, the neighbours' labels already explain its accuracy.

\section{Experiments}\label{sec:4}
We evaluate \textit{IDS-LLMBench} by designing experiments to answer the following research questions:

\begin{enumerate}[leftmargin=*,nosep]
\item Do LLMs detect intrusions as well as classical classifiers trained on the same labeled flows, and which prompting mode (zero-shot, few-shot or retrieval) works best?
\item How do the models fail (missed attacks, false alarms or constant answers), and for which attack types?
\item How robust are the results to the choice of test flows, to the few-shot examples and to failed requests?
\item Can an LLM detect an attack family for which no labeled flow is available?
\item How much inference time does an LLM add per flow?
\end{enumerate}

\subsection{Experimental Setup}\label{sec:4.1}
\textbf{Models and Platform.} We evaluate 21 open-weight LLMs (Table~\ref{tab:Table2}), each once per prompting mode, which gives 63 runs. Requests go to Purdue GenAI Studio through its OpenAI-compatible chat API with temperature 0 and seed 0. Two machines run the benchmark in parallel and share one API rate limit (20 requests per minute by default): a Windows machine for the non-reasoning models and a Linux server for the reasoning models (Qwen3, DeepSeek-R1 and GPT-oss). Gemma3:12b and Gemma3:1b run through Ollama on a free Colab T4 GPU. Only public CICIDS-style flow data is sent to any of these services.

\textbf{Data and Splits.} All models see the same IDS2025 flows and splits (Section~\ref{sec:3.2}): a 1,009-flow test set (500 Normal and 509 attacks), a 2,009-flow retrieval pool, and 10 fixed few-shot examples. Models were chosen in two stages. A 100-flow screen of all models and modes (a random subset of the test flows) selected every model with a retrieval accuracy of at least 0.90, which gave 18 models; three further models (marked \textdagger{}) were added for reference, which gives the 21 models of Table~\ref{tab:Table2}. The other 909 test flows serve as a held-out check (Section~\ref{sec:5.5}).

\textbf{Prompting Setup.} The three prompting modes are described in Section~\ref{sec:3.3}. The full message layout, with examples of the few-shot and retrieval prompts, is in Section~\ref{sec:3.3}.

\textbf{Metrics.} We report accuracy, precision, recall and F1 for the Attack class, and the false-alarm rate (FPR), the share of Normal flows flagged as attacks. FPR is reported next to F1 because F1 rewards a model that flags everything. Per-attack-type recall shows which families a model misses. Requests without a usable answer count as wrong, so each model's fail rate is an upper bound on how much its accuracy is understated.

\textbf{Statistical Tests.} We give 95\% bootstrap intervals over the test flows (about $\pm$0.012 for the top retrieval models, up to $\pm$0.023 for the weakest, and $\pm$0.025 to 0.03 for the other modes) and compare models on the same flows with exact two-sided McNemar tests, Holm-corrected within each family of 21 tests. ``No significant difference'' is not evidence of equivalence: the top five retrieval models disagree with each other on only 15 to 27 flows, so power is limited. Each configuration runs once, so the intervals describe test-set sampling and not the run-to-run variance of the LLMs.

\subsection{Baselines}\label{sec:4.2}
We compare every LLM with classical references trained on labeled flows from the same splits (Section~\ref{sec:3.5}). They use no LLM and show how much of each result the labeled data alone already explains.

\begin{itemize}[leftmargin=*,nosep]
\item \textbf{Random forest (full).} Trained on the full labeled training data; the strongest reference.
\item \textbf{Random forest (pool).} Trained only on the 2,009-flow retrieval pool, the same labeled flows that retrieval mode can see.
\item \textbf{kNN, k = 1 and k = 8.} Nearest-neighbour classifiers on the same log1p-standardised features and the same pool as retrieval mode, so retrieval mode and kNN see the same neighbours; k = 8 is the majority vote of the 8 neighbours.
\item \textbf{Constant predictors.} Always answering Attack scores 0.504 and always answering Normal scores 0.496 on the test set.
\end{itemize}

\subsection{Main Results}\label{sec:4.3}

\textbf{Retrieval Is the Best Mode for Every Model.} Table~\ref{tab:Table3} gives the accuracy and FPR of all 21 models in the three modes. Table~\ref{tab:Table5} gives the baselines. Retrieval is the best mode for every model. It beats few-shot and zero-shot with $p < 0.0001$ in each case (exact McNemar test). The best retrieval accuracy is 0.966 (Gemma4:26b-a4b). The best few-shot accuracy is 0.839 and the best zero-shot accuracy is 0.795. Both come from Qwen2.5:72b. So the best mode is 0.13 above the best few-shot result and 0.17 above the best zero-shot result. The gain is largest for small models. Gemma3:1b scores 0.503 in few-shot and 0.488 in zero-shot, which is chance level. In retrieval it scores 0.952. Mistral:latest goes from 0.496 in zero-shot to 0.952. Retrieval also narrows the gap between models. The 21 retrieval accuracies span 0.819 to 0.966. The few-shot accuracies span 0.503 to 0.839. The zero-shot accuracies span 0.488 to 0.795. The retrieved flows therefore carry much of the signal. The LLM adds less than its size would suggest.

\textbf{No LLM Exceeds the Random Forest.} The random forest trained on the full data reaches 0.988. No LLM matches it in any mode. In retrieval, all 21 models are significantly worse than this forest. The closest is Gemma4:26b-a4b. It is right on 8 flows where the forest is wrong. The forest is right on 30 flows where it is wrong (Holm-corrected $p = 0.0005$). The 95\% interval of the best LLM ends at 0.977. The interval of the forest starts at 0.981. The two do not overlap. The comparison with kNN is closer. One-nearest-neighbour reaches 0.957. In retrieval mode, 13 of the 21 models are statistically indistinguishable from it. Eight models are significantly worse. None is significantly better. Retrieval also does not beat the random forest trained on the pool alone (0.969). This forest sees the same 2,009 labeled flows as retrieval mode. An LLM that reads the nearest flows therefore does not use them better than a classical classifier does.

\textbf{Overall Ranking.} Table~\ref{tab:Table4} ranks the models by their mean accuracy over the three modes. Qwen2.5:72b is first with 0.866. It is the best model in zero-shot and few-shot, and it is second in retrieval. The next models are far behind. Phi4:latest has 0.797 and Gemma3:27b has 0.790. Gemma4:26b-a4b has the best retrieval accuracy but ranks only seventh (0.761). Its few-shot and zero-shot accuracies are low. The models at the bottom share one pattern. They score well in retrieval but fall to a constant answer or to chance level in the other two modes. Examples are Mistral:latest, Gemma3:1b and Qwen3:1.7b. The mean is a summary, not a statistical test. Models ranked 2 to 13 lie within about 0.07 of each other. We therefore read the FPR of each mode next to the mean.

\begin{table}[t!]\centering\small
\caption{Accuracy and false-alarm rate (FPR) of 21 LLMs on 1,009 test flows, sorted by retrieval accuracy; retrieval is the best mode for every model}\label{tab:Table3}
\resizebox{\linewidth}{!}{%
\begin{tabular}{lrrrrrr}
\toprule
Model & Retrieval acc & Retrieval FPR & Few-shot acc (one draw) & Few-shot FPR & Zero-shot acc & Zero-shot FPR \\
\midrule
Gemma4:26b-a4b & \textbf{0.966} & 0.030 & 0.734 & 0.248 & 0.582 & 0.072 \\
Qwen2.5:72b & 0.963 & \textbf{0.026} & \textbf{0.839} & \textbf{0.234} & \textbf{0.795} & 0.160 \\
Llama3.3:70b & 0.960 & 0.038 & 0.803 & 0.360 & 0.600 & 0.170 \\
Qwen3.8:27b & 0.959 & 0.038 & 0.686 & 0.318 & 0.645 & 0.302 \\
Llama3.1:70b-instruct & 0.958 & \textbf{0.026} & 0.787 & 0.310 & 0.501 & 0.060 \\
Gemma3:27b & 0.956 & 0.054 & 0.692 & 0.620 & 0.722 & 0.180 \\
Gemma3:1b \textdaggerdbl{} & 0.952 & 0.050 & 0.503 & 1.000 & 0.488 & \textbf{0.024} \\
Mistral:latest & 0.952 & 0.040 & 0.554 & 0.900 & 0.496 & 0.000 \\
Qwen3:30b & 0.950 & 0.066 & 0.639 & 0.690 & 0.661 & 0.602 \\
Gemma3:12b \textdaggerdbl{} & 0.942 & 0.090 & 0.789 & 0.416 & 0.507 & 0.504 \\
Phi4:latest & 0.941 & 0.082 & 0.718 & 0.424 & 0.732 & 0.236 \\
Qwen3:8b & 0.941 & 0.088 & 0.589 & 0.828 & 0.556 & 0.776 \\
Qwen3:4b & 0.940 & 0.084 & 0.586 & 0.816 & 0.588 & 0.742 \\
Llama4:latest & 0.931 & 0.094 & 0.734 & 0.510 & 0.630 & 0.078 \\
DeepSeek-R1:32b & 0.923 & 0.102 & 0.697 & 0.590 & 0.637 & 0.502 \\
Qwen3:32b & 0.909 & 0.164 & 0.685 & 0.630 & 0.629 & 0.726 \\
Qwen3:14b \textdagger{} & 0.903 & 0.174 & 0.622 & 0.758 & 0.584 & 0.808 \\
DeepSeek-R1:14b & 0.903 & 0.138 & 0.682 & 0.516 & 0.681 & 0.564 \\
Qwen3:1.7b & 0.881 & 0.052 & 0.531 & 0.696 & 0.505 & 0.074 \\
GPT-oss:120b \textdagger{} & 0.863 & 0.112 & 0.709 & 0.414 & 0.611 & 0.310 \\
GPT-oss:latest \textdagger{} & 0.819 & 0.220 & 0.650 & 0.582 & 0.635 & 0.426 \\
\bottomrule
\end{tabular}
}
\par\smallskip{\footnotesize \textdagger{} reference model; \textdaggerdbl{} run on Colab/Ollama. Few-shot accuracy is for the original draw of the 10 examples; other draws are in Table~\ref{tab:Table8} (Section~\ref{sec:5.5}). Precision, recall and F1 are in Tables~\ref{tab:TableB1} to~\ref{tab:TableB3} (Appendix~\ref{app:B}). Best result in each column in bold; Mistral's zero-shot FPR of 0.000 is not marked because it answers Normal for every flow.}
\end{table}

\begin{table}[H]\centering\small
\caption{Mean accuracy over retrieval, few-shot and zero-shot (1,009 test flows), with the false-alarm rate of each mode; Qwen2.5:72b has the highest mean accuracy (0.866)}\label{tab:Table4}
\resizebox{0.95\linewidth}{!}{%
\begin{tabular}{lllllll}
\toprule
\# & Model & Retrieval & Few-shot & Zero-shot & Mean acc. & FPR (R / F / Z) \\
\midrule
1 & Qwen2.5:72b & 0.963 & \textbf{0.839} & \textbf{0.795} & \textbf{0.866} & 0.026 / 0.234 / 0.160 \\
2 & Phi4:latest & 0.941 & 0.718 & 0.732 & 0.797 & 0.082 / 0.424 / 0.236 \\
3 & Gemma3:27b & 0.956 & 0.692 & 0.722 & 0.790 & 0.054 / 0.620 / 0.180 \\
4 & Llama3.3:70b & 0.960 & 0.803 & 0.600 & 0.788 & 0.038 / 0.360 / 0.170 \\
5 & Llama4:latest & 0.931 & 0.734 & 0.630 & 0.765 & 0.094 / 0.510 / 0.078 \\
6 & Qwen3.8:27b & 0.959 & 0.686 & 0.645 & 0.763 & 0.038 / 0.318 / 0.302 \\
7 & Gemma4:26b-a4b & \textbf{0.966} & 0.734 & 0.582 & 0.761 & 0.030 / 0.248 / 0.072 \\
8 & DeepSeek-R1:14b & 0.903 & 0.682 & 0.681 & 0.755 & 0.138 / 0.516 / 0.564 \\
9 & DeepSeek-R1:32b & 0.923 & 0.697 & 0.637 & 0.752 & 0.102 / 0.590 / 0.502 \\
10 & Qwen3:30b & 0.950 & 0.639 & 0.661 & 0.750 & 0.066 / 0.690 / 0.602 \\
11 & Llama3.1:70b-instruct & 0.958 & 0.787 & 0.501 & 0.749 & 0.026 / 0.310 / 0.060 \\
12 & Gemma3:12b \textdaggerdbl{} & 0.942 & 0.789 & 0.507 & 0.746 & 0.090 / 0.416 / 0.504 \\
13 & Qwen3:32b & 0.909 & 0.685 & 0.629 & 0.741 & 0.164 / 0.630 / 0.726 \\
14 & GPT-oss:120b \textdagger{} & 0.863 & 0.709 & 0.611 & 0.728 & 0.112 / 0.414 / 0.310 \\
15 & Qwen3:4b & 0.940 & 0.586 & 0.588 & 0.705 & 0.084 / 0.816 / 0.742 \\
16 & Qwen3:14b \textdagger{} & 0.903 & 0.622 & 0.584 & 0.703 & 0.174 / 0.758 / 0.808 \\
17 & GPT-oss:latest \textdagger{} & 0.819 & 0.650 & 0.635 & 0.701 & 0.220 / 0.582 / 0.426 \\
18 & Qwen3:8b & 0.941 & 0.589 & 0.556 & 0.695 & 0.088 / 0.828 / 0.776 \\
19 & Mistral:latest & 0.952 & 0.554 & 0.496 & 0.667 & 0.040 / 0.900 / 0.000 \\
20 & Gemma3:1b \textdaggerdbl{} & 0.952 & 0.503 & 0.488 & 0.648 & 0.050 / 1.000 / 0.024 \\
21 & Qwen3:1.7b & 0.881 & 0.531 & 0.505 & 0.639 & 0.052 / 0.696 / 0.074 \\
\bottomrule
\end{tabular}
}
\par\smallskip{\footnotesize Few-shot uses the original example draw. \textdagger{} reference model, \textdaggerdbl{} Colab run. Best result in each column in bold; a false-alarm rate of 0.000 (Mistral answers Normal for every flow in zero-shot) is not marked.}
\end{table}

\begin{table}[H]\centering\small
\caption{Classical baselines on the same 1,009 test flows; the random forest trained on the full data reaches an accuracy of 0.988, above every LLM.  Best result in each column in bold.}\label{tab:Table5}
\resizebox{\linewidth}{!}{%
\begin{tabular}{lrrrrr}
\toprule
Baseline & Accuracy & Precision & Recall & F1 & FPR \\
\midrule
Random forest, full training data & \textbf{0.988} & \textbf{0.986} & \textbf{0.990} & \textbf{0.988} & \textbf{0.014} \\
Random forest, pool only & 0.969 & 0.984 & 0.955 & 0.969 & 0.016 \\
kNN, k = 1 & 0.957 & 0.960 & 0.955 & 0.958 & 0.040 \\
kNN, k = 8 & 0.935 & 0.944 & 0.925 & 0.935 & 0.056 \\
\bottomrule
\end{tabular}
}
\end{table}

Table~\ref{tab:Table4} combines the three modes. Qwen2.5:72b is the strongest model overall (mean accuracy 0.866; best in zero-shot, second in retrieval and the lowest FPR among the leaders in every mode). Models whose retrieval score is high but whose few-shot and zero-shot answers collapse to a constant or to near chance (Mistral, Gemma3:1b, Qwen3:1.7b, Qwen3:4b, Qwen3:8b) sit at the bottom, which shows how much retrieval carries. The mean is a simple summary and not a statistical test: models ranked 2 to 13 lie within about 0.07 of each other, and a model can rank in the middle only through its retrieval score, so FPR must be read next to it. Table~\ref{tab:Table5} shows that the random forest trained on the full data is the strongest baseline (accuracy 0.988, FPR 0.014), and that even the random forest trained only on the 2,009-flow pool (0.969) and one-nearest-neighbour (0.957) score higher than most LLMs.

\section{Detailed Results and Discussion}\label{sec:5}

We provide now the main results from our experiments along with related insights.

\subsection{Retrieval mode ties nearest neighbours but does not beat them}\label{sec:5.1}
\textbf{T}\textbf{op Retrieval Models Are Statistically Tied.} The top retrieval models are statistically tied. The 95\% interval is about $\pm$0.012. Gemma4:26b-a4b (0.966), Qwen2.5:72b (0.963), Llama3.3:70b (0.960) and the next seven models therefore cannot be ranked against each other. We then compare each model with the one-nearest-neighbour classifier (0.957). For 13 of the 21 models, the difference is not significant. Eight models are significantly worse: the two DeepSeek-R1 models, both GPT-oss models, Llama4, Qwen3:1.7b, Qwen3:14b and Qwen3:32b. No model is significantly better. All 21 models are also significantly worse than the full-data random forest, in every mode. In retrieval mode, the closest is Gemma4:26b-a4b. It is right on 8 flows where the forest is wrong. The forest is right on 30 flows where it is wrong (Holm $p = 0.0005$). The upper confidence bound of the best LLM (0.977) is below the lower bound of the random forest (0.981).

\textbf{Model Size Does Not Decide the Result.} Two key patterns emerge from these results. First, model size does not consistently predict performance. Qwen3:4b (0.940) outperforms Qwen3:32b (0.909), while Gemma3:1b \textdaggerdbl{} (0.952) achieves performance comparable to models more than twenty times larger. One possible explanation is that retrieved flows provide most of the discriminative information, with LLMs relying primarily on their nearest neighbours. However, this hypothesis was not explicitly evaluated. Second, lower accuracy arises from distinct error patterns across models. Qwen3:32b and Qwen3:14b achieve recall of 0.98 but incorrectly flag 16–17\% of Normal flows. In contrast, the two GPT-oss models miss 65 and 66 of the 199 DoS/DDoS flows, respectively.

\subsection{Few-shot and zero-shot fail in different ways}\label{sec:5.2}
\textbf{Zero-shot Misses Attacks or Over-alarms.} Without retrieval, models fail in two opposite ways. Some miss attacks. Others raise too many false alarms. A change of mode can move a model from one failure to the other. In zero-shot, many models miss attacks or collapse to one answer. Mistral answers Normal for every flow (accuracy 0.496, recall 0). Gemma3:1b catches only 4 attacks. Llama3.1:70b has a recall of 0.071. Llama4 and Gemma4 are precise but miss about two thirds or more of the attacks. Other models over-alarm. The Qwen3 models of 4B to 32B and DeepSeek-R1:14b flag 56 to 81\% of the Normal flows. No reasoning model reaches 0.70 accuracy in zero-shot. Qwen2.5:72b, the best zero-shot model, scores 0.795.

\textbf{Few-shot Mostly Over-alarms.} In few-shot mode, nearly all models exhibit high false-positive rates (FPRs), ranging from 0.23 to 1.00. Only five models (Qwen2.5:72b, Gemma4, Qwen3.8:27b, Llama3.3:70b, and Llama3.1:70b) maintain FPRs at or below 0.36. Mistral incorrectly flags 90\% of Normal flows, while Gemma3:1b flags all of them. The ten fixed examples, containing 60\% attacks, may bias models toward predicting Attack. Although this effect was not tested separately, the draw ablation in Section~\ref{sec:5.5} demonstrates sensitivity to example selection. Few-shot significantly outperforms zero-shot for 11 models and is never significantly worse. However, McNemar's test evaluates correctness rather than prediction behavior. For Mistral and Gemma3:1b, the two modes show no significant difference despite shifting from flagging almost nothing to almost everything. This highlights the limitations of accuracy alone and the importance of reporting FPR alongside F1. For example, Gemma3:27b and DeepSeek-R1:32b achieve few-shot F1 scores of 0.765–0.766, but their FPRs remain high at 0.62 and 0.59, respectively.

\subsection{Which attack types are missed}\label{sec:5.3}
\textbf{DoS/DDoS Is the Weak Point of Retrieval.} Retrieval substantially improves PortScan and Web Attack detection for nearly all models (Table~\ref{tab:Table6}). However, LLMs underperform classical models on DoS/DDoS detection. Even strong LLMs miss 6 to 19 of 199 flows, compared with only one missed by the random forest. For Botnet, all LLMs detect 7 to 12 of the 14 flows. However, Botnet, Infiltration, and Web Attack have small sample sizes (14, 8, and 16 flows, respectively). A single flow can therefore change class-specific accuracy by 6 to 12 percentage points, making model rankings on these classes unreliable.

\begin{table}[H]\centering\small
\caption{Attacks caught per type in retrieval mode (flows detected out of flows in the class); DoS/DDoS is the class on which the LLMs fall furthest behind the random forest}\label{tab:Table6}
\resizebox{\linewidth}{!}{%
\begin{tabular}{lrrrrr}
\toprule
Attack type (flows) & Random forest & kNN k=1 & Gemma4:26b-a4b & Qwen2.5:72b & GPT-oss:120b \textdagger{} \\
\midrule
PortScan (194) & \textbf{194} & \textbf{194} & \textbf{194} & \textbf{194} & \textbf{194} \\
DoS/DDoS (199) & \textbf{198} & 184 & 184 & 180 & 133 \\
Brute Force (78) & \textbf{78} & 77 & \textbf{78} & \textbf{78} & 66 \\
Web Attack (16) & \textbf{16} & \textbf{16} & \textbf{16} & \textbf{16} & \textbf{16} \\
Botnet ARES (14) & \textbf{14} & 10 & 10 & 9 & 11 \\
Infiltration (8) & 4 & 5 & \textbf{8} & \textbf{8} & 7 \\
\bottomrule
\end{tabular}
}
\par\smallskip{\footnotesize Per-type counts for all 21 models and modes are in Tables~\ref{tab:TableC1} to~\ref{tab:TableC3} (Appendix~\ref{app:C}). Best result in each row in bold.}
\end{table}

\textbf{Few-shot }\textbf{Recall Follows the False-alarm Rate.} Few-shot recall is closely associated with the false-alarm rate. Mistral, Gemma3:1b, Gemma3:27b, and the Qwen3 models detect nearly all attacks across classes, but also flag most Normal flows as attacks. Among models with fewer false alarms, Qwen2.5:72b and Phi4 each miss approximately half of the Brute Force flows (39 and 37 of 78, respectively). Similarly, Gemma4 and Qwen3.8:27b detect only 57 and 66 of 199 DoS/DDoS flows, respectively. Zero-shot PortScan detection reveals a distinct limitation. Without examples, Gemma3:12b detects only 16 of 194 PortScan flows, while Llama4, Llama3.1:70b, and Gemma3:1b detect just 6, 5, and 1, respectively. In contrast, the Qwen3 models and Phi4 detect between 149 and 194 flows.

\subsection{Hard flows and majority voting}\label{sec:5.4}
\textbf{Hard Flows Are Shared across Models.} In retrieval mode, 565 of the 1,009 flows are classified correctly by all 21 models, and 41 are missed by more than half of them. Where those 41 flows are concerned, the random forest is correct on 36 and kNN k=1 on only 8, which is consistent with retrieval-mode LLMs following their retrieved neighbours (not proven as a cause). Four Normal flows are wrong for all 21 models. Their nearest labeled neighbours are attack flows (5 to 8 of 8): one resembles a port scan and three are port-80 flows with the same response size as typical DoS flows. We keep them in the test set, treat them as irreducible ambiguity in flow-level features or possible label noise, and have not verified the original labels (Table~\ref{tab:TableH1} in Appendix~\ref{app:H} describes the four flows).

\textbf{Majority Voting Does Not Help.} The substantial overlap in classification errors limits the benefits of ensemble voting. Across the 909 held-out flows, majority voting among the top 3, 5, 7, 11, or all 21 models (top-$k$ chosen on the 100 screen flows) achieves accuracies of 0.964, 0.965, 0.964, 0.963, and 0.960, respectively. All configurations underperform the best individual model (0.966). Moreover, they perform significantly worse than random forest and are statistically indistinguishable from kNN. Increasing the number of voters also raises the false-positive rate (FPR) from 0.032 to 0.047.

\subsection{Robustness of the results}\label{sec:5.5}
\textbf{Held-out flows.} The 100-flow screening set is a random subset of the 1,009 test flows and is therefore not independent of the final evaluation set. To address this overlap, we re-evaluate all runs on the remaining 909 flows. As shown in Table~\ref{tab:Table7}, accuracy changes by at most 0.027 across runs, with mean changes ranging from 0.001 to 0.007 across prompting modes. Model rankings remain highly stable, with Spearman rank correlations of at least 0.991 in every mode. No model shifts by more than two rank positions. The largest changes occur for Qwen3:4b and Qwen3:30b, which also exhibit the highest numbers of failed requests. Statistical significance results remain unchanged on the 909 held-out flows, with one exception. The few-shot advantage of Qwen2.5:72b over zero-shot is no longer statistically significant (Holm-adjusted $p = 0.130$), compared with $p = 0.0315$ on the full 1,009-flow test set.

\begin{table}[H]\centering\small
\caption{Accuracy on the 909 held-out flows against the 1,009 test flows (21 models per mode); the mean absolute change is at most 0.007 and the model ranking is stable (Spearman $\rho$ of at least 0.991)}\label{tab:Table7}
\resizebox{\linewidth}{!}{%
\begin{tabular}{lrrrr}
\toprule
Mode & Mean abs. change & Max abs. change & Spearman $\rho$ & Largest rank move \\
\midrule
Retrieval & 0.001 & 0.004 & 0.994 & 2 \\
Few-shot & 0.005 & 0.015 & 0.991 & 2 \\
Zero-shot & 0.007 & 0.027 & 0.994 & 2 \\
\bottomrule
\end{tabular}
}
\end{table}

\textbf{Few-shot results depend on the examples.} The 10 few-shot examples are one random draw, so we repeat the few-shot run for the five best few-shot models of the Windows machine with two new draws of the same recipe (4 Normal and 1 per attack type; seeds 1 and 2) and unchanged test flows (Table~\ref{tab:Table8}). No model is stable except Llama4: accuracy ranges are 0.09 to 0.16 for four of the five models, far larger than the bootstrap interval ($\pm$0.025 to 0.03). The best model changes with the draw (Qwen2.5:72b, Gemma4:26b-a4b, then Llama4), and Qwen2.5:72b goes from first to second to last. Rank correlations between draws are $-$0.21, $-$0.87 and +0.20 (Spearman, five models, descriptive only), so no two draws agree on the ranking. The mean over the five models also falls from 0.78 to 0.71 in the third draw. Retrieval and zero-shot do not use a fixed draw, which makes retrieval the most reliable mode.

\begin{table}[H]\centering\small
\caption{Few-shot accuracy for three draws of the 10 examples (1,009 test flows); the accuracy of a model changes by up to 0.156 between draws and the best model differs per draw}\label{tab:Table8}
\resizebox{0.85\linewidth}{!}{%
\begin{tabular}{lrrrr}
\toprule
Model & Original draw & Seed 1 & Seed 2 & Range \\
\midrule
Gemma4:26b-a4b & 0.734 & \textbf{0.866} & 0.725 & 0.141 \\
Llama3.1:70b-instruct & 0.787 & 0.729 & 0.696 & 0.091 \\
Llama3.3:70b & 0.803 & 0.746 & 0.712 & 0.091 \\
Llama4:latest & 0.734 & 0.761 & \textbf{0.741} & \textbf{0.027} \\
Qwen2.5:72b & \textbf{0.839} & 0.779 & 0.683 & 0.156 \\
Mean of the five & 0.779 & 0.776 & 0.711 &  \\
\bottomrule
\end{tabular}
}
\par\smallskip{\footnotesize False-alarm rates move too (for example Llama3.1:70b 0.25 to 0.47 and Llama3.3:70b 0.28 to 0.50); see Table~\ref{tab:TableE1} in Appendix~\ref{app:E}. Best result in each column in bold.}
\end{table}

Inspecting the examples (Table~\ref{tab:TableE3} in Appendix~\ref{app:E}) suggests one reason. In the third draw, a benign example has the shape of a typical DoS/DDoS flow (76 s duration, port 80, 11,607 backward bytes), while the DoS/DDoS example looks like a port scan (5 microseconds, two forward and no backward packets). A proxy that labels each test flow with the label of its nearest example catches 0.40 of DoS/DDoS flows in that draw, against 0.93 and 0.975 in the other two, in line with the LLMs, which catch 61 to 79 of 199 DoS/DDoS flows in the third draw for four of five models and 172 to 196 in the second (Table~\ref{tab:TableE2}). The proxy does not explain Gemma4's 57 caught in the original draw or the false-alarm swings, and the evidence is correlational, so we read it as a plausible mechanism rather than a cause. Averaged over the three draws, the mean accuracy of the five models lies between 0.737 and 0.775 (Gemma4:26b-a4b 0.775, Qwen2.5:72b 0.767, Llama3.3:70b 0.754, Llama4 0.745, Llama3.1:70b 0.737), a spread of only 0.04, which is no larger than the bootstrap interval of a single draw ($\pm$0.025 to 0.03), so the means do not give a reliable ranking either. We recommend reporting a range over several draws and not ranking models on a single few-shot draw.

\textbf{Failed requests.} Requests that return no usable answer are scored as wrong. Fail rates are 0\% for every model on the Windows machine and below 5\% elsewhere (largest: Qwen3:4b zero-shot at 4.8\%, Qwen3:30b at 1.4 to 2.8\%), so accuracy is understated by at most the fail rate. To test whether the token limit is the cause, we reran the 74 failed Qwen3:4b requests with a limit of 16,384 tokens (twice the original): all 74 returned an answer, the recovered requests took 13 to 76 s (median 32 s), within the range of ordinary requests of this model, so we cannot tell whether they had reached the original limit, and accuracy rose by only 0.004 to 0.021 (retrieval 0.940 to 0.944, few-shot 0.586 to 0.598, zero-shot 0.588 to 0.609). We read this as mostly transient empty replies from the service, and the main tables keep the same rule for all models. Appendix~\ref{app:G} gives the fail rates of the finished runs and the details of the probe.

\subsection{Detecting an attack family the model has never been shown}\label{sec:5.6}
\textbf{Hidden-family Protocol.} Unseen (zero-day) attacks are a central motivation for LLM-based IDSs, and IDS-Agent reports a zero-day recall of 0.61 on its own datasets. We test this with a leave-one-family-out protocol on two models, Gemma4:26b-a4b and Qwen2.5:72b. For each hidden family H (DoS/DDoS, PortScan, Brute Force or Botnet ARES), all flows of H are removed from the retrieval pool and from the few-shot examples (10 examples become 9), so no labeled flow of H is available. The test set is up to 100 flows of H plus 150 Normal flows from the same test set. The random forest and the kNN classifiers are retrained on the reduced pool. Examples carry only binary labels, never the family name. Zero-shot prompts contain no examples, so hiding a family from the pool and from the few-shot set does not change them. We therefore reuse the zero-shot answers and do not repeat the runs. Table~\ref{tab:Table9} gives the recall on each hidden family; Table~\ref{tab:TableD1} in Appendix~\ref{app:D} gives the false-alarm rates and balanced accuracies. Figure~\ref{fig:hidden} in Appendix~\ref{app:I} contrasts a hidden-family run with the main run
and shows the prompt variant without family names.

\begin{table}[H]\centering\small
\caption{Recall on the hidden family; retrieval drops to the kNN level (mean recall 0.11), whereas few-shot prompting retains partial recall (mean 0.71 and 0.63)}\label{tab:Table9}
\resizebox{\linewidth}{!}{%
\begin{tabular}{lrrrrrrr}
\toprule
Hidden family (flows) & Retrieval Gemma4 & Retrieval Qwen2.5:72b & Few-shot Gemma4 & Few-shot Qwen2.5:72b & kNN k=1 & kNN k=8 & RF (pool) \\
\midrule
DoS/DDoS (100) & 0.06 & 0.04 & 0.34 & \textbf{0.73} & 0.01 & 0.00 & 0.00 \\
PortScan (100) & 0.00 & 0.04 & \textbf{1.00} & \textbf{1.00} & 0.00 & 0.00 & 0.00 \\
Brute Force (78) & 0.37 & 0.35 & \textbf{1.00} & 0.13 & 0.04 & 0.26 & 0.08 \\
Botnet ARES (14) & 0.00 & 0.00 & 0.50 & \textbf{0.64} & 0.00 & 0.00 & 0.00 \\
Mean & 0.11 & 0.11 & \textbf{0.71} & 0.63 & 0.01 & 0.06 & 0.02 \\
\bottomrule
\end{tabular}
}
\par\smallskip{\footnotesize With the family visible, Gemma4 retrieval catches 194 of 194 PortScan, 184 of 199 DoS/DDoS, 78 of 78 Brute Force and 10 of 14 Botnet flows. Best result in each row in bold.}
\end{table}

\textbf{Retrieval }\textbf{Collapses on an Unseen Family.} Retrieval performance deteriorates substantially for unseen attack families, approaching that of classical baselines. Both LLMs achieve a mean recall of 0.11, compared with 0.06 for kNN ($k=8$) and 0.02 for random forest. Their balanced accuracy ranges from 0.49 to 0.67. Brute Force is the only attack family for which retrieval retains meaningful recall (0.35–0.37). However, this performance is not significantly different from kNN ($k=8$), with $p$-values of 0.22 and 0.38. These findings suggest that retrieval-based detection, whether using LLMs or kNN, relies heavily on the availability of labeled neighbours from the same attack family.

\textbf{Few-shot }\textbf{Keeps Partial, Model-dependent Recall.} Few-shot prompting retains partial recall on unseen attack families, with mean values of 0.71 and 0.63. However, performance varies substantially across models and attack families. Gemma4 achieves perfect recall on Brute Force (1.00) but performs poorly on DoS/DDoS (0.34), consistent with its limited performance when DoS/DDoS examples are available. In contrast, Qwen2.5:72b retains higher recall on DoS/DDoS (0.73) but performs poorly on Brute Force (0.13), below its false-positive rate of 0.27. Both models achieve perfect recall on PortScan (1.00). Compared with kNN ($k=8$), few-shot prompting significantly improves recall on DoS/DDoS, PortScan, and Botnet for both models. However, these gains are accompanied by false-positive rates of 0.14–0.27, comparable to those observed in the main evaluation. This suggests that a general bias toward predicting Attack may partly explain the retained recall. Nevertheless, the balanced accuracy of 0.88–0.90 on PortScan indicates that the improvement cannot be attributed solely to this bias.

\textbf{The Family List in the Prompt Is Not the Reason.} Because the system message names the attack families generically, we repeated the few-shot runs with a message that omits the list (Table~\ref{tab:TableD2} in Appendix~\ref{app:D}). Mean recall changes by at most 0.02 for either model, so the partial generalisation does not come from the family names; false alarms are equal or slightly higher without them (by 0.01 to 0.09). The results use two models, one few-shot draw and a Botnet class of 14 flows, and IDS-Agent's zero-day recall is measured on different data and a different protocol, so the numbers are not comparable. We conclude that retrieval is the best mode for known families and the worst for new ones, while few-shot trades false alarms and model-dependent holes for some coverage of new ones.

\subsection{Inference cost}\label{sec:5.7}
\textbf{Median }\textbf{Latency Varies by a Factor of 70.} Median latency per request ranges from 0.28 s to 19.8 s across the 21 models (Table~\ref{tab:TableF1}). We measured it in a separate controlled run in retrieval mode on 100 flows per model, one request at a time and with no other benchmark jobs running, in three runs on the same server. Latency is the wall-clock time per request recorded by the client, excluding rate-limit waits, and the first three requests per model are dropped. A Gemma4:26b-a4b sentinel timed on 30 flows before and after each run had a stable median in the first two runs (0.28 s and 0.29 s; 0.29 s and 0.29 s). In the third run, which covered the two DeepSeek-R1 models, it rose from 0.24 s to 0.31 s, so those two timings are less certain. None of the 2,100 timed requests failed.

\begin{table}[H]\centering\small
\caption{Median latency per request (in seconds) in retrieval mode; the median ranges from 0.28 s (Gemma4:26b-a4b) to 19.84 s (DeepSeek-R1:32b)}\label{tab:TableF1}
\begin{tabular}{llll}
\toprule
Non-reasoning model & Median (s) & Reasoning model & Median (s) \\
\midrule
Gemma4:26b-a4b & \textbf{0.28} & GPT-oss:120b & \textbf{1.61} \\
Gemma3:1b & 0.48 & Qwen3:1.7b & 2.16 \\
Llama4 & 0.92 & GPT-oss:latest & 3.17 \\
Mistral & 1.06 & Qwen3:8b & 5.44 \\
Gemma3:12b & 1.36 & Qwen3:14b & 7.02 \\
Gemma3:27b & 2.19 & Qwen3:4b & 7.86 \\
Phi4 & 2.42 & DeepSeek-R1:14b & 8.82 \\
Llama3.1:70b & 3.64 & Qwen3.8:27b & 9.60 \\
Llama3.3:70b & 3.64 & Qwen3:30b & 11.07 \\
Qwen2.5:72b & 3.85 & Qwen3:32b & 11.12 \\
 &  & DeepSeek-R1:32b & 19.84 \\
\bottomrule
\end{tabular}
\par\smallskip{\footnotesize Median over the 97 timed requests per model in retrieval mode (100 flows, first 3 dropped). Best result in each column in bold.}
\end{table}

\textbf{Reasoning Models Are Slower.} Non-reasoning models take 0.28 to 3.85 s per request; the 70B-class models cluster at 3.6 to 3.9 s, and within the Gemma family latency follows size (1b 0.48 s, 12b 1.36 s, 27b 2.19 s). Reasoning models take 1.6 to 19.8 s, with the slowest being DeepSeek-R1:32b (19.8 s) and the Qwen3 models of 27B to 32B (9.6 to 11.1 s). Latency is not strictly increasing with size inside the Qwen3 family (Qwen3:4b 7.9 s, Qwen3:8b 5.4 s), and the spread of a single model can be wide (Qwen3:30b: median 11.1 s, 90th percentile 24 s). Gemma4:26b-a4b is both the most accurate model in retrieval and the fastest, and Gemma3:1b (0.952 at 0.48 s) and Mistral (0.952 at 1.06 s) are the best small options; the fast GPT-oss models are among the least accurate. Because result rows do not store token counts, we cannot separate thinking time from answering time, and the speed of the mixture-of-experts models is a hypothesis we did not test.

Slower models are not more accurate. The best reasoning model in retrieval mode, Qwen3.8:27b (0.959 at 9.6 s), scores below the three best non-reasoning models, which answer in 0.3 to 3.9 s: Gemma4:26b-a4b (0.966), Qwen2.5:72b (0.963) and Llama3.3:70b (0.960). The slowest model, DeepSeek-R1:32b, needs 19.8 s per request and reaches only 0.923. The differences among the top models lie within the 95\% interval, so we read this as no accuracy gain from the extra time, not as proof that reasoning models are worse.

\textbf{T}\textbf{imings Depend on Load.} These timings describe the shared GenAI Studio service at one time of day. Earlier measurements taken while two machines shared a rate limit were three to seven times higher for the reasoning Qwen3 and DeepSeek-R1 models (for example Qwen3:4b 58 s against 7.9 s) and similar for most non-reasoning models, which shows how strongly such numbers depend on load; we report only the controlled run and use it descriptively, not to rank models. Gemma3:12b and Gemma3:1b were timed on GenAI Studio, while their accuracy in Table~\ref{tab:Table3} comes from Colab.

\subsection{Summary of Model Strengths}\label{sec:5.8}
\textbf{No Model Is Best at Everything.} Table~\ref{tab:Table10} summarizes model performance across five predefined criteria: retrieval accuracy of at least 0.95, retrieval false-positive rate of at most 0.05, few-shot accuracy of at least 0.75, zero-shot accuracy of at least 0.70, and mean accuracy across the three prompting modes of at least 0.75. A check mark indicates that a model satisfies the corresponding criterion. Qwen2.5:72b is the only model that meets all five criteria. Llama3.3:70b and Llama3.1:70b-instruct satisfy the retrieval and few-shot criteria but fall short in zero-shot performance. In contrast, many smaller and reasoning-oriented models fail to meet any criterion, consistent with their lower rankings in Table~\ref{tab:Table4}.

\begin{table}[H]\centering\small
\caption{Summary of which models meet each performance bar (1,009 test flows); only Qwen2.5:72b meets all five bars}\label{tab:Table10}
\begin{tabular}{lcccccc}
\toprule
Model & \shortstack{Retrieval\\acc.\ $\ge$ 0.95} & \shortstack{Retrieval\\FPR $\le$ 0.05} & \shortstack{Few-shot\\acc.\ $\ge$ 0.75} & \shortstack{Zero-shot\\acc.\ $\ge$ 0.70} & \shortstack{Mean\\acc.\ $\ge$ 0.75} & Checks \\
\midrule
Qwen2.5:72b & \checkmark{} & \checkmark{} & \checkmark{} & \checkmark{} & \checkmark{} & 5 \\
Phi4:latest &  &  &  & \checkmark{} & \checkmark{} & 2 \\
Gemma3:27b & \checkmark{} &  &  & \checkmark{} & \checkmark{} & 3 \\
Llama3.3:70b & \checkmark{} & \checkmark{} & \checkmark{} &  & \checkmark{} & 4 \\
Llama4:latest &  &  &  &  & \checkmark{} & 1 \\
Qwen3.8:27b & \checkmark{} & \checkmark{} &  &  & \checkmark{} & 3 \\
Gemma4:26b-a4b & \checkmark{} & \checkmark{} &  &  & \checkmark{} & 3 \\
DeepSeek-R1:14b &  &  &  &  & \checkmark{} & 1 \\
DeepSeek-R1:32b &  &  &  &  & \checkmark{} & 1 \\
Qwen3:30b & \checkmark{} &  &  &  & \checkmark{} & 2 \\
Llama3.1:70b-instruct & \checkmark{} & \checkmark{} & \checkmark{} &  &  & 3 \\
Gemma3:12b &  &  & \checkmark{} &  &  & 1 \\
Qwen3:32b &  &  &  &  &  & 0 \\
GPT-oss:120b &  &  &  &  &  & 0 \\
Qwen3:4b &  &  &  &  &  & 0 \\
Qwen3:14b &  &  &  &  &  & 0 \\
GPT-oss:latest &  &  &  &  &  & 0 \\
Qwen3:8b &  &  &  &  &  & 0 \\
Mistral:latest & \checkmark{} & \checkmark{} &  &  &  & 2 \\
Gemma3:1b & \checkmark{} & \checkmark{} &  &  &  & 2 \\
Qwen3:1.7b &  &  &  &  &  & 0 \\
\bottomrule
\end{tabular}
\par\smallskip{\footnotesize A check means the bar is met; Checks counts the checks per model. Models are in the order of Table~\ref{tab:Table4}. The thresholds are descriptive cut points chosen to separate the models, not a statistical test.}
\end{table}

\section{Ethical Concerns}\label{sec:6}
The benchmark uses a public, labeled network-flow dataset (IDS2025) that contains flow statistics only: no payloads, user content or personal data. The prompts therefore carry no personal information, and we sent only this public data to the hosted models. The benchmark classifies flows and does not generate attacks or exploit code. Two risks remain. A detector that is wrong in the ways we show (for example missing unseen attack families, or flagging a large share of benign traffic) could give false assurance or cause alert fatigue if deployed without human review, so we present the results as a comparison and not as evidence that any model is ready for production. Second, the per-family results could tell an attacker which attack families LLM detectors miss. We report them because defenders need them and because the weakness (no labeled neighbours for a new family) is generic and already well known for classical detectors.

\section{Limitations}\label{sec:7}
We made several design choices to keep the benchmark controlled and affordable. Each choice limits what the results can show. For each limitation below, we state what we did, why we did it, what it costs us, and what we would do next.

\begin{enumerate}[leftmargin=*,itemsep=0.6em]
\item \textbf{One Run per Model and Mode.} We run each configuration once, with temperature 0 and seed 0. A fixed seed makes repeated calls as similar as possible. Repetition is also expensive. One pass over the 63 runs already sends 63,567 requests, and at the shared limit of 20 requests per minute this takes about 53 hours. Hosted models may still vary between calls, so we have no run-to-run variance for the main tables. The bootstrap intervals cover test-set sampling only. Repeated runs would show how stable the ties among the top retrieval models are.

\item \textbf{One Dataset and One Task.} All results come from IDS2025 and from binary Normal-versus-Attack detection. We chose a single dataset so that every model, mode and baseline sees the same flows and the same splits. Any difference is then due to the model or the prompt and not to the data. A second dataset would add another 63 runs. The cost is that our conclusions about multi-class detection, other traffic types (IoT, enterprise logs) and other datasets are untested. We release the splits, prompts and scripts so that others can repeat the benchmark on new datasets and setups.

\item \textbf{Small Attack Classes.} The test set has 1,009 flows, and each flow costs one request per model and mode, so a larger test set multiplies the cost. The attack families keep their frequency in the data, so the rare ones receive few flows: 8 Infiltration, 14 Botnet and 16 Web Attack flows. One flow changes the recall of such a class by 6 to 12 points. Per-class results for these families are therefore noisy, and we do not rank models on them. The hidden-family study is also small. It uses two models, Gemma4:26b-a4b and Qwen2.5:72b (the best retrieval model and the best few-shot model), and one few-shot draw. A larger study would need more flows from the rare families and more models.

\item \textbf{Few-shot Depends on One Fixed Draw.} The main few-shot column uses one draw of 10 examples. To limit the cost, we repeated the few-shot run with two new draws for only five models, the five best few-shot models of the Windows machine. Section~\ref{sec:5.5} shows that the ranking changes with the draw. We explain this with a nearest-example proxy, but the evidence is correlational. We did not run a causal test that changes the examples one at a time, and we did not run the ablation arms with more Normal or Brute Force examples. These tests are part of our future work, together with more draws for all 21 models.

\item \textbf{Failed Requests Are Scored as Wrong.} A request that returns no usable label counts as an error. We chose this rule so that dropped requests never inflate accuracy and so that all models follow the same rule. The cost is that accuracy is understated for the few models with failures (at most 4.8\%). We tested the token limit only for Qwen3:4b, the model with the highest fail rate. The result files do not store token counts, so we cannot verify the cause of the empty replies. In future runs, we will log token counts and test a retry policy.

\item \textbf{Model Selection Used 100 Flows.} Running all three modes on the full test set for every available model was too costly. We therefore screened the models on 100 flows and kept every model with a retrieval accuracy of at least 0.90 (18 models), plus three reference models. The screen reuses test flows, so the final test is not fully independent of the selection step. The 909-flow re-score shows that this does not change our conclusions. The screen is also noisy, and a model that scored below 0.90 on it was not run in full, so such a model could be better than its screen score suggests. Future selection should use a separate split that does not overlap with the test flows.

\end{enumerate}

\section{Conclusion}\label{sec:8}
Network intrusion detection needs detectors that are accurate, adaptable and easy for analysts to use. LLMs promise this, but earlier studies evaluated one model with one prompt and rarely compared it with a classical classifier trained on the same flows. This paper presented \textit{IDS-LLMBench}, a controlled benchmark for binary intrusion detection on IDS2025. It compares 21 open-weight LLMs in three prompting modes (zero-shot, few-shot and retrieval) on the same 1,009 test flows, against random forest and nearest-neighbour baselines. We used exact McNemar tests with Holm correction, scored failed requests as errors, and added five robustness studies: a 909-flow held-out check, hard flows and majority voting, a few-shot example-draw ablation, a leave-one-attack-family-out test and a controlled latency measurement.

Our experiments lead to four main findings. First, retrieval is the best mode for every model. The best retrieval accuracy is 0.966 (Gemma4:26b-a4b), against 0.839 for few-shot and 0.795 for zero-shot (both Qwen2.5:72b). Second, retrieval does not beat a classical classifier. Thirteen of the 21 retrieval runs are statistically indistinguishable from one-nearest-neighbour (0.957), none is significantly better, and all 21 are significantly worse than a random forest trained on the full data (0.988). Majority voting over up to 21 models does not help either (0.960 to 0.965). Third, few-shot results depend strongly on the examples. Accuracy changes by up to 0.16 when the 10 examples are redrawn, and the best model changes with the draw. Fourth, an attack family that is hidden from the labeled data exposes the limits of retrieval. Retrieval falls to the level of the classical baselines (mean recall 0.11), whereas few-shot keeps partial, model-dependent recall (0.63 to 0.71) at the cost of more false alarms. Finally, the median latency is 0.28 to 19.8 s per request, and the slower reasoning models are not more accurate.

Taken together, our results suggest that on known traffic, LLMs are a poor replacement for a trained classifier. Their potential value may lie where labeled data is scarce, but we have not tested this. This work is a step toward evidence-based use of LLMs in network intrusion detection, because it shows which claims hold up under statistical tests and which do not. We release the code, splits and prompts, with a split hash and a test-set fingerprint, so that the community can reproduce the benchmark and extend it with new models and datasets. Future work should repeat the benchmark on more datasets and on multi-class detection, test hybrid designs that route flows between a classifier and an LLM, and report results over several example draws.

\section*{Reproducibility}
Code, prompts, the split file and all result files are available at \url{https://github.com/MustafaAbdallah0/IDS-LLMBench-Benchmarking-Different-Large-Language-Models-for-Network-Intrusion-Detection}. Splits use seed 42 and are fixed in \texttt{data/splits.csv} (MD5 78667bfc1ab26a9d2c4d1c7128224aee); the 1,009-flow test set has the fingerprint 0f37b0978263. Temperature is 0 and the seed is 0 for all models. API keys are read from an environment variable and are never stored in the code or results. The Windows runs used an earlier version of the answer parser. Re-parsing all 65,774 stored answers with the final version of \texttt{bench.py} changes 94 labels, and among the 21 models only Gemma3:1b in zero-shot mode is affected (0.488 as reported, 0.496 re-parsed); we report the stored predictions throughout, and no conclusion depends on this difference.

\bibliographystyle{plainnat}
\bibliography{references}

\appendix

\section*{Appendix}

\counterwithin*{table}{section}\renewcommand{\thetable}{\thesection.\arabic{table}}
\section{Feature list}\label{app:A}
Each flow is presented to the model as one JSON object that contains the 37 CICFlowMeter features listed below (durations and inter-arrival times are given in microseconds and lengths in bytes). The source port is excluded because it is an ephemeral value that does not describe the behaviour of a flow, and the remaining 41 of the 79 feature columns of the dataset are not shown to the models.

Table~\ref{tab:TableA1} groups the features by the property that they describe, so that each flow is characterised by its port and protocol, its volume and packet sizes, its timing, its TCP flag behaviour and its window and header sizes, as well as by the ratio of downstream to upstream traffic.

\begin{table}[H]\centering\footnotesize
\caption{The 37 features shown to the models, by group; the eight groups cover ports, volume, packet sizes, timing, TCP flags, headers and windows, and the up/down ratio}\label{tab:TableA1}
\begin{tabular}{>{\raggedright\arraybackslash}p{\dimexpr(\linewidth-4\tabcolsep)*243/1000\relax}>{\raggedright\arraybackslash}p{\dimexpr(\linewidth-4\tabcolsep)*757/1000\relax}}
\toprule
Group & Features \\
\midrule
Port and protocol & Destination Port, Protocol \\
Duration and counts & Flow Duration, Total Fwd Packets, Total Backward Packets \\
Bytes & Total Length of Fwd Packets, Total Length of Bwd Packets, Flow Bytes/s, Flow Packets/s \\
Packet length & Fwd Packet Length Max, Fwd Packet Length Mean, Bwd Packet Length Max, Bwd Packet Length Mean, Packet Length Mean, Packet Length Std, Average Packet Size \\
Timing & Flow IAT Mean, Flow IAT Std, Flow IAT Max, Fwd IAT Mean, Bwd IAT Mean, Active Mean, Idle Mean \\
TCP flags & Fwd PSH Flags, FIN Flag Count, SYN Flag Count, RST Flag Count, PSH Flag Count, ACK Flag Count, URG Flag Count \\
Headers and windows & Fwd Header Length, Bwd Header Length, Init\_Win\_bytes\_forward, Init\_Win\_bytes\_backward, min\_seg\_size\_forward, act\_data\_pkt\_fwd \\
Ratio & Down Up Ratio \\
\bottomrule
\end{tabular}
\end{table}

\section{Precision, recall and F1 for all models}\label{app:B}
This appendix reports the attack-class metrics on the 1,009 test flows, with Attack as the positive class. The symbol \textdagger{} denotes an additional model run for reference, and \textdaggerdbl{} denotes a run on Colab with Ollama. Requests that return no usable answer are counted as wrong.

Table~\ref{tab:TableB1} shows that retrieval mode yields high precision and recall for most models: 18 of the 21 models reach an F1 of at least 0.90, and the best F1 is 0.966 (Gemma4:26b-a4b). For 13 models the recall exceeds the precision, which means that false alarms outnumber missed attacks. The lowest F1 values belong to the two GPT-oss models (0.827 and 0.861) and to Qwen3:1.7b (0.874), the latter because of a low recall (0.815).

\begin{table}[H]\centering\small
\caption{Precision, recall, F1 and FPR in retrieval mode; 18 of 21 models reach an F1 of at least 0.90 and the best F1 is 0.966 (Gemma4:26b-a4b)}\label{tab:TableB1}
\resizebox{\linewidth}{!}{%
\begin{tabular}{lrrrrr}
\toprule
Model & Acc & Precision & Recall & F1 & FPR \\
\midrule
Gemma4:26b-a4b & \textbf{0.966} & 0.970 & 0.963 & \textbf{0.966} & 0.030 \\
Qwen2.5:72b & 0.963 & \textbf{0.974} & 0.953 & 0.963 & \textbf{0.026} \\
Llama3.3:70b & 0.960 & 0.963 & 0.959 & 0.961 & 0.038 \\
Qwen3.8:27b & 0.959 & 0.962 & 0.957 & 0.960 & 0.038 \\
Llama3.1:70b-instruct & 0.958 & \textbf{0.974} & 0.943 & 0.958 & \textbf{0.026} \\
Gemma3:27b & 0.956 & 0.948 & 0.967 & 0.957 & 0.054 \\
Gemma3:1b \textdaggerdbl{} & 0.952 & 0.951 & 0.955 & 0.953 & 0.050 \\
Mistral:latest & 0.952 & 0.960 & 0.945 & 0.952 & 0.040 \\
Qwen3:30b & 0.950 & 0.937 & 0.967 & 0.952 & 0.066 \\
Gemma3:12b \textdaggerdbl{} & 0.942 & 0.917 & 0.972 & 0.944 & 0.090 \\
Phi4:latest & 0.941 & 0.923 & 0.963 & 0.942 & 0.082 \\
Qwen3:8b & 0.941 & 0.918 & 0.969 & 0.943 & 0.088 \\
Qwen3:4b & 0.940 & 0.921 & 0.963 & 0.941 & 0.084 \\
Llama4:latest & 0.931 & 0.912 & 0.955 & 0.933 & 0.094 \\
DeepSeek-R1:32b & 0.923 & 0.904 & 0.947 & 0.925 & 0.102 \\
Qwen3:32b & 0.909 & 0.859 & \textbf{0.980} & 0.916 & 0.164 \\
Qwen3:14b \textdagger{} & 0.903 & 0.851 & 0.978 & 0.910 & 0.174 \\
DeepSeek-R1:14b & 0.903 & 0.874 & 0.943 & 0.907 & 0.138 \\
Qwen3:1.7b & 0.881 & 0.941 & 0.815 & 0.874 & 0.052 \\
GPT-oss:120b \textdagger{} & 0.863 & 0.884 & 0.839 & 0.861 & 0.112 \\
GPT-oss:latest \textdagger{} & 0.819 & 0.799 & 0.857 & 0.827 & 0.220 \\
\bottomrule
\end{tabular}
}
\par\smallskip{\footnotesize Best result in each column in bold.}
\end{table}

Table~\ref{tab:TableB2} shows that few-shot prompting shifts the models toward the Attack label: the recall exceeds the precision for 20 of the 21 models, no model reaches a precision of 0.90, and 13 models flag at least half of the Normal flows. Qwen2.5:72b has the best F1 (0.851), and several models obtain a recall of 0.99 or higher only because they flag almost every flow, for example Mistral (recall 1.000, FPR 0.900) and Gemma3:1b (recall 0.998, FPR 1.000).

\begin{table}[H]\centering\small
\caption{Precision, recall, F1 and FPR in few-shot mode (original draw of the 10 examples); no model reaches a precision of 0.90 and 13 of 21 models flag at least half of the Normal flows}\label{tab:TableB2}
\resizebox{0.85\linewidth}{!}{%
\begin{tabular}{lrrrrr}
\toprule
Model & Acc & Precision & Recall & F1 & FPR \\
\midrule
Qwen2.5:72b & \textbf{0.839} & \textbf{0.799} & 0.912 & \textbf{0.851} & \textbf{0.234} \\
Llama3.3:70b & 0.803 & 0.731 & 0.963 & 0.831 & 0.360 \\
Gemma3:12b \textdaggerdbl{} & 0.789 & 0.708 & 0.990 & 0.826 & 0.416 \\
Llama3.1:70b-instruct & 0.787 & 0.743 & 0.882 & 0.807 & 0.310 \\
Llama4:latest & 0.734 & 0.660 & 0.974 & 0.787 & 0.510 \\
Gemma4:26b-a4b & 0.734 & 0.746 & 0.717 & 0.731 & 0.248 \\
Phi4:latest & 0.718 & 0.673 & 0.857 & 0.754 & 0.424 \\
GPT-oss:120b \textdagger{} & 0.709 & 0.671 & 0.829 & 0.742 & 0.414 \\
DeepSeek-R1:32b & 0.697 & 0.628 & 0.978 & 0.765 & 0.590 \\
Gemma3:27b & 0.692 & 0.621 & 0.998 & 0.766 & 0.620 \\
Qwen3.8:27b & 0.686 & 0.688 & 0.690 & 0.689 & 0.318 \\
Qwen3:32b & 0.685 & 0.616 & 0.994 & 0.761 & 0.630 \\
DeepSeek-R1:14b & 0.682 & 0.634 & 0.876 & 0.735 & 0.516 \\
GPT-oss:latest \textdagger{} & 0.650 & 0.606 & 0.878 & 0.717 & 0.582 \\
Qwen3:30b & 0.639 & 0.587 & 0.963 & 0.729 & 0.690 \\
Qwen3:14b \textdagger{} & 0.622 & 0.572 & 0.996 & 0.727 & 0.758 \\
Qwen3:8b & 0.589 & 0.551 & 0.998 & 0.710 & 0.828 \\
Qwen3:4b & 0.586 & 0.550 & 0.980 & 0.705 & 0.816 \\
Mistral:latest & 0.554 & 0.531 & \textbf{1.000} & 0.693 & 0.900 \\
Qwen3:1.7b & 0.531 & 0.525 & 0.754 & 0.619 & 0.696 \\
Gemma3:1b \textdaggerdbl{} & 0.503 & 0.504 & 0.998 & 0.670 & 1.000 \\
\bottomrule
\end{tabular}
}
\par\smallskip{\footnotesize Best result in each column in bold.}
\end{table}

Table~\ref{tab:TableB3} shows that the zero-shot behaviour differs widely between models. Qwen2.5:72b (F1 0.787) and Phi4 (0.726) are the most balanced, five Qwen3 and DeepSeek-R1 models (Qwen3:4b, 14b, 30b, 32b and DeepSeek-R1:14b) reach a recall of 0.91 to 0.98 at false-alarm rates of 0.56 to 0.81, and seven models, among them Mistral, Gemma3:1b and Llama3.1:70b-instruct, detect fewer than 40\% of the attacks.

\begin{table}[H]\centering\small
\caption{Precision, recall, F1 and FPR in zero-shot mode; the best F1 is 0.787 (Qwen2.5:72b) and Mistral never predicts an attack}\label{tab:TableB3}
\resizebox{0.8\linewidth}{!}{%
\begin{tabular}{lrrrrr}
\toprule
Model & Acc & Precision & Recall & F1 & FPR \\
\midrule
Qwen2.5:72b & \textbf{0.795} & \textbf{0.827} & 0.750 & \textbf{0.787} & 0.160 \\
Phi4:latest & 0.732 & 0.752 & 0.701 & 0.726 & 0.236 \\
Gemma3:27b & 0.722 & 0.780 & 0.627 & 0.695 & 0.180 \\
DeepSeek-R1:14b & 0.681 & 0.625 & 0.921 & 0.744 & 0.564 \\
Qwen3:30b & 0.661 & 0.609 & 0.919 & 0.732 & 0.602 \\
Qwen3.8:27b & 0.645 & 0.667 & 0.593 & 0.628 & 0.302 \\
DeepSeek-R1:32b & 0.637 & 0.611 & 0.774 & 0.683 & 0.502 \\
GPT-oss:latest \textdagger{} & 0.635 & 0.624 & 0.695 & 0.658 & 0.426 \\
Llama4:latest & 0.630 & 0.818 & 0.344 & 0.484 & 0.078 \\
Qwen3:32b & 0.629 & 0.578 & \textbf{0.978} & 0.727 & 0.726 \\
GPT-oss:120b \textdagger{} & 0.611 & 0.637 & 0.534 & 0.581 & 0.310 \\
Llama3.3:70b & 0.600 & 0.691 & 0.373 & 0.485 & 0.170 \\
Qwen3:4b & 0.588 & 0.556 & 0.912 & 0.690 & 0.742 \\
Qwen3:14b \textdagger{} & 0.584 & 0.550 & 0.969 & 0.701 & 0.808 \\
Gemma4:26b-a4b & 0.582 & 0.774 & 0.242 & 0.368 & 0.072 \\
Qwen3:8b & 0.556 & 0.536 & 0.882 & 0.667 & 0.776 \\
Gemma3:12b \textdaggerdbl{} & 0.507 & 0.512 & 0.519 & 0.515 & 0.504 \\
Qwen3:1.7b & 0.505 & 0.560 & 0.092 & 0.159 & 0.074 \\
Llama3.1:70b-instruct & 0.501 & 0.545 & 0.071 & 0.125 & 0.060 \\
Mistral:latest & 0.496 & 0.000 & 0.000 & 0.000 & 0.000 \\
Gemma3:1b \textdaggerdbl{} & 0.488 & 0.250 & 0.008 & 0.015 & \textbf{0.024} \\
\bottomrule
\end{tabular}
}
\par\smallskip{\footnotesize Best result in each column in bold; a false-alarm rate of 0.000 (Mistral answers Normal for every flow in zero-shot) is not marked.}
\end{table}

\section{Per-attack-type recall}\label{app:C}
This appendix reports the number of attacks detected per class out of the class size (PortScan 194, DoS/DDoS 199, Brute Force 78, Web Attack 16, Botnet ARES 14 and Infiltration 8; 500 Normal flows). FAR denotes the false-alarm rate computed by the per-type script, which can be slightly lower than the FPR in Appendix~\ref{app:B} for runs with failed requests, so FPR values should be quoted from Appendix~\ref{app:B}. Because a single flow of the smaller classes changes the recall of the class by 6 to 12 points, models should not be ranked on these classes.

Table~\ref{tab:TableC1} shows that the per-class results in retrieval mode are uniform except for DoS/DDoS. Every LLM detects all 16 Web Attack flows, 20 of the 21 LLMs detect at least 190 of the 194 PortScan flows, and the median model detects 77 of the 78 Brute Force flows, whereas the number of detected DoS/DDoS flows ranges from 133 (GPT-oss:120b) to 193 (Qwen3:32b) of 199, against 198 for the random forest.

\begin{table}[H]\centering\small
\caption{Attacks caught per class in retrieval mode; every LLM detects all 16 Web Attack flows, whereas the DoS/DDoS detections range from 133 to 193 of 199}\label{tab:TableC1}
\resizebox{\linewidth}{!}{%
\begin{tabular}{lrrrrrrrr}
\toprule
Model & Recall & FAR & PortScan & DoS/DDoS & Brute Force & Web Attack & Botnet & Infiltration \\
\midrule
Random forest (full) & \textbf{0.990} & \textbf{0.014} & \textbf{194} & \textbf{198} & \textbf{78} & \textbf{16} & \textbf{14} & 4 \\
kNN k=1 & 0.955 & 0.040 & \textbf{194} & 184 & 77 & \textbf{16} & 10 & 5 \\
Qwen3:32b & 0.980 & 0.164 & \textbf{194} & 193 & \textbf{78} & \textbf{16} & 11 & 7 \\
Qwen3:14b \textdagger{} & 0.978 & 0.174 & \textbf{194} & 193 & 77 & \textbf{16} & 10 & \textbf{8} \\
Gemma3:12b \textdaggerdbl{} & 0.972 & 0.090 & \textbf{194} & 187 & \textbf{78} & \textbf{16} & 12 & \textbf{8} \\
Qwen3:8b & 0.969 & 0.084 & \textbf{194} & 190 & 77 & \textbf{16} & 10 & 6 \\
Gemma3:27b & 0.967 & 0.054 & \textbf{194} & 187 & 77 & \textbf{16} & 11 & 7 \\
Qwen3:30b & 0.967 & 0.048 & \textbf{194} & 185 & \textbf{78} & \textbf{16} & 11 & \textbf{8} \\
Gemma4:26b-a4b & 0.963 & 0.030 & \textbf{194} & 184 & \textbf{78} & \textbf{16} & 10 & \textbf{8} \\
Phi4:latest & 0.963 & 0.082 & \textbf{194} & 184 & 77 & \textbf{16} & 11 & \textbf{8} \\
Qwen3:4b & 0.963 & 0.078 & \textbf{194} & 183 & \textbf{78} & \textbf{16} & 11 & \textbf{8} \\
Llama3.3:70b & 0.959 & 0.038 & \textbf{194} & 184 & \textbf{78} & \textbf{16} & 9 & 7 \\
Qwen3.8:27b & 0.957 & 0.038 & \textbf{194} & 182 & \textbf{78} & \textbf{16} & 10 & 7 \\
Gemma3:1b \textdaggerdbl{} & 0.955 & 0.050 & \textbf{194} & 182 & 77 & \textbf{16} & 11 & 6 \\
Llama4:latest & 0.955 & 0.094 & 193 & 184 & 75 & \textbf{16} & 11 & 7 \\
Qwen2.5:72b & 0.953 & 0.026 & \textbf{194} & 180 & \textbf{78} & \textbf{16} & 9 & \textbf{8} \\
DeepSeek-R1:32b & 0.947 & 0.102 & \textbf{194} & 177 & 77 & \textbf{16} & 12 & 6 \\
Mistral:latest & 0.945 & 0.040 & \textbf{194} & 180 & 77 & \textbf{16} & 7 & 7 \\
DeepSeek-R1:14b & 0.943 & 0.138 & 190 & 182 & 76 & \textbf{16} & 10 & 6 \\
Llama3.1:70b-instruct & 0.943 & 0.026 & \textbf{194} & 181 & 72 & \textbf{16} & 10 & 7 \\
GPT-oss:latest \textdagger{} & 0.857 & 0.212 & 193 & 134 & 76 & \textbf{16} & 10 & 7 \\
GPT-oss:120b \textdagger{} & 0.839 & 0.112 & \textbf{194} & 133 & 66 & \textbf{16} & 11 & 7 \\
Qwen3:1.7b & 0.815 & 0.052 & 161 & 157 & 70 & \textbf{16} & 6 & 5 \\
\bottomrule
\end{tabular}
}
\par\smallskip{\footnotesize Best result in each column in bold.}
\end{table}

Table~\ref{tab:TableC2} shows that the few-shot recall is tied to the false-alarm rate: all 12 models with a recall of at least 0.95 have a FAR of at least 0.36. Among the models with fewer false alarms, Qwen2.5:72b and Phi4 detect only 39 and 37 of the 78 Brute Force flows, and Gemma4:26b-a4b and Qwen3.8:27b detect only 57 and 66 of the 199 DoS/DDoS flows.

\begin{table}[H]\centering\small
\caption{Attacks caught per class in few-shot mode (original draw); all 12 models with a recall of at least 0.95 have a false-alarm rate of at least 0.36}\label{tab:TableC2}
\resizebox{\linewidth}{!}{%
\begin{tabular}{lrrrrrrrr}
\toprule
Model & Recall & FAR & PortScan & DoS/DDoS & Brute Force & Web Attack & Botnet & Infiltration \\
\midrule
Mistral:latest & \textbf{1.000} & 0.900 & \textbf{194} & \textbf{199} & \textbf{78} & \textbf{16} & \textbf{14} & \textbf{8} \\
Qwen3:8b & 0.998 & 0.820 & \textbf{194} & 198 & \textbf{78} & \textbf{16} & \textbf{14} & \textbf{8} \\
Gemma3:27b & 0.998 & 0.614 & \textbf{194} & 198 & \textbf{78} & \textbf{16} & \textbf{14} & \textbf{8} \\
Gemma3:1b \textdaggerdbl{} & 0.998 & 1.000 & \textbf{194} & 198 & \textbf{78} & \textbf{16} & \textbf{14} & \textbf{8} \\
Qwen3:14b \textdagger{} & 0.996 & 0.758 & \textbf{194} & \textbf{199} & 77 & \textbf{16} & 13 & \textbf{8} \\
Qwen3:32b & 0.994 & 0.630 & \textbf{194} & 198 & 77 & \textbf{16} & 13 & \textbf{8} \\
Gemma3:12b \textdaggerdbl{} & 0.990 & 0.416 & \textbf{194} & 195 & \textbf{78} & \textbf{16} & 13 & \textbf{8} \\
Qwen3:4b & 0.980 & 0.790 & 185 & 198 & \textbf{78} & \textbf{16} & \textbf{14} & \textbf{8} \\
DeepSeek-R1:32b & 0.978 & 0.590 & 190 & 196 & 74 & \textbf{16} & \textbf{14} & \textbf{8} \\
Llama4:latest & 0.974 & 0.510 & \textbf{194} & 187 & \textbf{78} & \textbf{16} & 13 & \textbf{8} \\
Llama3.3:70b & 0.963 & 0.360 & \textbf{194} & 188 & 72 & \textbf{16} & 12 & \textbf{8} \\
Qwen3:30b & 0.963 & 0.656 & 190 & 189 & 74 & \textbf{16} & \textbf{14} & 7 \\
Qwen2.5:72b & 0.912 & \textbf{0.234} & \textbf{194} & 194 & 39 & \textbf{16} & 13 & \textbf{8} \\
Llama3.1:70b-instruct & 0.882 & 0.310 & \textbf{194} & 144 & 75 & \textbf{16} & 12 & \textbf{8} \\
GPT-oss:latest \textdagger{} & 0.878 & 0.576 & 193 & 150 & 69 & \textbf{16} & 12 & 7 \\
DeepSeek-R1:14b & 0.876 & 0.516 & 157 & 194 & 62 & 15 & 11 & 7 \\
Phi4:latest & 0.857 & 0.424 & \textbf{194} & 172 & 37 & \textbf{16} & 12 & 5 \\
GPT-oss:120b \textdagger{} & 0.829 & 0.414 & \textbf{194} & 128 & 66 & 15 & 12 & 7 \\
Qwen3:1.7b & 0.754 & 0.690 & 119 & 181 & 53 & \textbf{16} & 7 & \textbf{8} \\
Gemma4:26b-a4b & 0.717 & 0.248 & \textbf{194} & 57 & \textbf{78} & \textbf{16} & 12 & \textbf{8} \\
Qwen3.8:27b & 0.690 & 0.318 & \textbf{194} & 66 & 58 & \textbf{16} & 9 & \textbf{8} \\
\bottomrule
\end{tabular}
}
\par\smallskip{\footnotesize Best result in each column in bold.}
\end{table}

Table~\ref{tab:TableC3} shows the widest spread between models. The number of detected PortScan flows ranges from 0 (Mistral) to 194 (Qwen3:14b) and the number of detected DoS/DDoS flows from 0 to 199, and the median model detects 157 PortScan, 97 DoS/DDoS and 43 Brute Force flows. Six models detect at most 16 of the 194 PortScan flows, whereas Phi4, Qwen2.5:72b and the Qwen3 models of 4B to 32B detect 149 to 194.

\begin{table}[H]\centering\small
\caption{Attacks caught per class in zero-shot mode; the PortScan detections range from 0 to 194 of 194 across the models}\label{tab:TableC3}
\resizebox{\linewidth}{!}{%
\begin{tabular}{lrrrrrrrr}
\toprule
Model & Recall & FAR & PortScan & DoS/DDoS & Brute Force & Web Attack & Botnet & Infiltration \\
\midrule
Qwen3:32b & \textbf{0.978} & 0.726 & 191 & \textbf{199} & 70 & \textbf{16} & \textbf{14} & \textbf{8} \\
Qwen3:14b \textdagger{} & 0.969 & 0.808 & \textbf{194} & 194 & 67 & \textbf{16} & \textbf{14} & \textbf{8} \\
DeepSeek-R1:14b & 0.921 & 0.564 & 180 & 194 & 61 & 14 & 12 & \textbf{8} \\
Qwen3:30b & 0.919 & 0.568 & 177 & 185 & 70 & \textbf{16} & 12 & \textbf{8} \\
Qwen3:4b & 0.912 & 0.674 & 182 & 188 & 63 & 12 & 11 & \textbf{8} \\
Qwen3:8b & 0.882 & 0.776 & 149 & 195 & 67 & \textbf{16} & \textbf{14} & \textbf{8} \\
DeepSeek-R1:32b & 0.774 & 0.502 & 171 & 145 & 47 & 14 & 11 & 6 \\
Qwen2.5:72b & 0.750 & 0.160 & 174 & 158 & 25 & 15 & 4 & 6 \\
Phi4:latest & 0.701 & 0.236 & 191 & 79 & 51 & \textbf{16} & 12 & \textbf{8} \\
GPT-oss:latest \textdagger{} & 0.695 & 0.426 & 187 & 97 & 39 & 15 & 9 & 7 \\
Gemma3:27b & 0.627 & 0.180 & 153 & 78 & \textbf{78} & 0 & 5 & 5 \\
Qwen3.8:27b & 0.593 & 0.302 & 181 & 65 & 42 & 1 & 8 & 5 \\
GPT-oss:120b \textdagger{} & 0.534 & 0.310 & 157 & 56 & 36 & 12 & 9 & 2 \\
Gemma3:12b \textdaggerdbl{} & 0.519 & 0.504 & 16 & 146 & \textbf{78} & 15 & 1 & \textbf{8} \\
Llama3.3:70b & 0.373 & 0.170 & 132 & 46 & 9 & 0 & 1 & 2 \\
Llama4:latest & 0.344 & 0.078 & 6 & 126 & 43 & 0 & 0 & 0 \\
Gemma4:26b-a4b & 0.242 & 0.072 & 52 & 39 & 27 & 0 & 1 & 4 \\
Qwen3:1.7b & 0.092 & 0.066 & 11 & 27 & 6 & 2 & 0 & 1 \\
Llama3.1:70b-instruct & 0.071 & 0.060 & 5 & 29 & 2 & 0 & 0 & 0 \\
Gemma3:1b \textdaggerdbl{} & 0.008 & \textbf{0.024} & 1 & 2 & 0 & 1 & 0 & 0 \\
Mistral:latest & 0.000 & 0.000 & 0 & 0 & 0 & 0 & 0 & 0 \\
\bottomrule
\end{tabular}
}
\par\smallskip{\footnotesize Best result in each column in bold; a false-alarm rate of 0.000 (Mistral answers Normal for every flow in zero-shot) is not marked.}
\end{table}

\section{Hidden attack types}\label{app:D}
For each hidden family, the retrieval pool shrinks from 2,009 flows to 1,612 (DoS/DDoS), 1,622 (PortScan), 1,854 (Brute Force) or 1,980 (Botnet ARES), and the few-shot examples are reduced from 10 to 9. The test set consists of the hidden family (up to 100 flows) and 150 Normal flows drawn from the 1,009-flow test set, which gives 892 flows and 1,784 requests per model for the two modes. The zero-shot answers are reused, and the random forest and kNN classifiers are retrained on the reduced pool. Balanced accuracy (bal. acc.) is the mean of the recall on the hidden family and one minus the FPR on the 150 Normal flows.

Table~\ref{tab:TableD1} shows that the result on a hidden family depends on the prompting mode. With the family hidden, retrieval reaches a recall of 0.00 to 0.06 on DoS/DDoS, PortScan and Botnet ARES and a balanced accuracy of at most 0.67, whereas few-shot prompting keeps a PortScan recall of 1.00 for both models at false-alarm rates of 0.19 and 0.25.

\begin{table}[H]\centering\small
\caption{Recall, false-alarm rate and balanced accuracy with the family hidden; retrieval reaches a balanced accuracy of at most 0.67, whereas few-shot prompting reaches 0.88 to 0.90 on PortScan}\label{tab:TableD1}
\resizebox{\linewidth}{!}{%
\begin{tabular}{lllll}
\toprule
Hidden family & Model, mode & Recall & FPR & Bal. acc. \\
\midrule
DoS/DDoS & Gemma4, few-shot & 0.34 & 0.22 & 0.56 \\
DoS/DDoS & Qwen2.5:72b, few-shot & 0.73 & 0.19 & 0.77 \\
DoS/DDoS & Gemma4, retrieval & 0.06 & 0.00 & 0.53 \\
DoS/DDoS & Qwen2.5:72b, retrieval & 0.04 & 0.01 & 0.52 \\
PortScan & Gemma4, few-shot & 1.00 & 0.19 & 0.90 \\
PortScan & Qwen2.5:72b, few-shot & 1.00 & 0.25 & 0.88 \\
PortScan & Gemma4, retrieval & 0.00 & 0.03 & 0.49 \\
PortScan & Qwen2.5:72b, retrieval & 0.04 & 0.01 & 0.51 \\
Brute Force & Gemma4, few-shot & 1.00 & 0.27 & 0.86 \\
Brute Force & Qwen2.5:72b, few-shot & 0.13 & 0.27 & 0.43 \\
Brute Force & Gemma4, retrieval & 0.37 & 0.03 & 0.67 \\
Brute Force & Qwen2.5:72b, retrieval & 0.35 & 0.02 & 0.66 \\
Botnet ARES & Gemma4, few-shot & 0.50 & 0.14 & 0.68 \\
Botnet ARES & Qwen2.5:72b, few-shot & 0.64 & 0.20 & 0.72 \\
Botnet ARES & Gemma4, retrieval & 0.00 & 0.03 & 0.49 \\
Botnet ARES & Qwen2.5:72b, retrieval & 0.00 & 0.01 & 0.49 \\
\bottomrule
\end{tabular}
}
\par\smallskip{\footnotesize For comparison, the baselines have an FPR of 0.00 to 0.05 and a balanced accuracy of 0.48 to 0.51 (kNN k=1), an FPR of 0.03 to 0.07 and a balanced accuracy of 0.46 to 0.59 (kNN k=8), and an FPR of 0.00 to 0.03 and a balanced accuracy of 0.49 to 0.53 (random forest).}
\end{table}

We compare each model with kNN k=8 using paired exact McNemar tests on the flows of the hidden family. Few-shot prompting is significantly better than kNN k=8 on DoS/DDoS (Gemma4: 34 flows correct only for the LLM against 0 correct only for kNN; Qwen2.5:72b: 73 against 0), on PortScan (100 against 0 for both models), on Botnet (7 against 0 and 9 against 0) and, for Gemma4, on Brute Force (58 against 0). The few-shot run of Qwen2.5:72b on Brute Force is worse than kNN k=8 (10 against 20, p = 0.099), but this difference is not significant. Retrieval does not differ significantly from kNN k=8 on Brute Force (Gemma4: 26 against 17, p = 0.222; Qwen2.5:72b: 27 against 20, p = 0.382). On DoS/DDoS, the comparison is 6 against 0 for Gemma4 retrieval (p = 0.031 before correction) and 4 against 0 for Qwen2.5:72b retrieval (p = 0.125). The p-values are not corrected; after Holm correction over the eight few-shot comparisons, all few-shot gains listed above remain significant (Botnet: 0.031 for Gemma4 and 0.012 for Qwen2.5:72b).

To test whether the generic list of attack families in the system message contributes to these results, we repeated the few-shot runs with the list removed, using the same flows and the same 9 examples (Table~\ref{tab:TableD2}). Table~\ref{tab:TableD2} shows that removing the list of attack families from the system message changes the mean recall by at most 0.02 for either model, so the partial recall of few-shot prompting on a hidden family does not come from the names in the instruction. The false-alarm rate is higher without the list for every family and model.

\begin{table}[H]\centering\footnotesize
\caption{Few-shot prompting with and without the family list in the system message; removing the list changes the mean recall by at most 0.02 for either model}\label{tab:TableD2}
\begin{tabular}{>{\raggedright\arraybackslash}p{\dimexpr(\linewidth-12\tabcolsep)*148/1000\relax}>{\raggedright\arraybackslash}p{\dimexpr(\linewidth-12\tabcolsep)*197/1000\relax}>{\raggedright\arraybackslash}p{\dimexpr(\linewidth-12\tabcolsep)*148/1000\relax}>{\raggedright\arraybackslash}p{\dimexpr(\linewidth-12\tabcolsep)*148/1000\relax}>{\raggedright\arraybackslash}p{\dimexpr(\linewidth-12\tabcolsep)*153/1000\relax}>{\raggedright\arraybackslash}p{\dimexpr(\linewidth-12\tabcolsep)*206/1000\relax}}
\toprule
Hidden family & Model & Recall original / generic & FPR original / generic & Bal. acc. original / generic & Flows only generic right / only original right, p \\
\midrule
Botnet ARES & Gemma4 & 0.50 / 0.57 & 0.14 / 0.17 & 0.68 / 0.70 & 2 / 5, 0.45 \\
Brute Force & Gemma4 & 1.00 / 0.78 & 0.27 / 0.30 & 0.86 / 0.74 & 0 / 21, \textless{} 0.001 \\
DoS/DDoS & Gemma4 & 0.34 / 0.57 & 0.22 / 0.30 & 0.56 / 0.63 & 24 / 13, 0.10 \\
PortScan & Gemma4 & 1.00 / 1.00 & 0.19 / 0.28 & 0.90 / 0.86 & 0 / 13, \textless{} 0.001 \\
Botnet ARES & Qwen2.5:72b & 0.64 / 0.64 & 0.20 / 0.21 & 0.72 / 0.71 & 0 / 2, 0.50 \\
Brute Force & Qwen2.5:72b & 0.13 / 0.08 & 0.27 / 0.29 & 0.43 / 0.40 & 0 / 6, 0.03 \\
DoS/DDoS & Qwen2.5:72b & 0.73 / 0.74 & 0.19 / 0.21 & 0.77 / 0.77 & 3 / 4, 1.00 \\
PortScan & Qwen2.5:72b & 1.00 / 1.00 & 0.25 / 0.30 & 0.88 / 0.85 & 0 / 8, 0.01 \\
\bottomrule
\end{tabular}
\par\smallskip{\footnotesize The paired tests use all flows (attacks and Normal), so the small p-values for PortScan reflect additional false alarms and not lost recall. The p-values are not corrected for the 8 tests; after Holm correction, the differences for Gemma4 on Brute Force, Gemma4 on PortScan and Qwen2.5:72b on PortScan remain significant, whereas the difference for Qwen2.5:72b on Brute Force (p = 0.03) does not. Averaged over the four families, recall changes from 0.71 to 0.73 and FPR from 0.21 to 0.26 for Gemma4, and recall from 0.63 to 0.61 and FPR from 0.23 to 0.25 for Qwen2.5:72b (original to generic).}
\end{table}

\section{Few-shot example draws}\label{app:E}
The original set contains 10 examples (4 Normal and 1 of each of the six attack types). Seeds 1 and 2 draw new sets with the same recipe from flows that belong to no split, so that the test and pool rows remain unchanged. The five models are the five best few-shot models among those run on the machine for the non-reasoning models (Section~\ref{sec:4.1}).

Table~\ref{tab:TableE1} shows that the false-alarm rate also depends on the drawn examples: it changes by 0.22 for Llama3.1:70b-instruct (0.250 to 0.468) and for Llama3.3:70b (0.278 to 0.498), by 0.09 for Gemma4:26b-a4b (0.198 to 0.286), and by only 0.05 and 0.06 for Llama4 and Qwen2.5:72b.

\begin{table}[H]\centering\small
\caption{False-alarm rate of five models for the three draws of the few-shot examples; the rate of Llama3.1:70b and Llama3.3:70b changes by about 0.22 between draws}\label{tab:TableE1}
\begin{tabular}{lrrr}
\toprule
Model & FPR original & FPR seed 1 & FPR seed 2 \\
\midrule
Gemma4:26b-a4b & 0.248 & \textbf{0.198} & 0.286 \\
Llama3.1:70b-instruct & 0.310 & 0.468 & 0.250 \\
Llama3.3:70b & 0.360 & 0.498 & 0.278 \\
Llama4:latest & 0.510 & 0.462 & 0.484 \\
Qwen2.5:72b & \textbf{0.234} & 0.294 & \textbf{0.240} \\
\bottomrule
\end{tabular}
\par\smallskip{\footnotesize Best result in each column in bold.}
\end{table}

Table~\ref{tab:TableE2} locates the accuracy changes between draws in individual classes. In seed 2, four of the five models detect only 61 to 79 of the 199 DoS/DDoS flows, whereas Llama3.1:70b-instruct, Llama3.3:70b and Qwen2.5:72b detect 144 to 194 in the original draw, and the Brute Force detections of Qwen2.5:72b vary between 22 and 45 of 78.

\begin{table}[H]\centering\small
\caption{Attacks caught in the original draw, seed 1 and seed 2 (only the classes that moved are shown); in seed 2, four of the five models detect only 61 to 79 of the 199 DoS/DDoS flows}\label{tab:TableE2}
\resizebox{\linewidth}{!}{%
\begin{tabular}{lllll}
\toprule
Model & DoS/DDoS (of 199) & Brute Force (of 78) & Botnet (of 14) & Other \\
\midrule
Gemma4:26b-a4b & 57 / 172 / 66 & 78 / 77 / 78 & 12 / 9 / 13 &  \\
Llama3.1:70b-instruct & 144 / 194 / 61 & 75 / 50 / 65 & 12 / 8 / 6 & PortScan (of 194): 194 / 194 / 171 \\
Llama3.3:70b & 188 / 196 / 79 & 72 / 78 / 65 & 12 / 10 / 6 & PortScan: 194 / 194 / 183 \\
Llama4:latest & 187 / 191 / 181 & 78 / 78 / 78 & 13 / 13 / 13 &  \\
Qwen2.5:72b & 194 / 194 / 62 & 39 / 22 / 45 & 13 / 2 / 6 & Infiltration (of 8): 8 / 6 / 6 \\
\bottomrule
\end{tabular}
}
\vspace{-2mm}
\end{table}

We compare the accuracy of the draws with paired exact McNemar tests. For the original draw against seed 2, Gemma4 (p = 0.27) and Llama4 (p = 0.51) do not differ significantly, whereas Llama3.1:70b, Llama3.3:70b and Qwen2.5:72b differ at p \textless{} 0.0001. For the original draw against seed 1, all five models differ significantly: Gemma4 +0.132, Llama3.1:70b $-$0.057, Llama3.3:70b $-$0.056, Llama4 +0.027 and Qwen2.5:72b $-$0.060 (all p $\le$ 0.0036). For seed 1 against seed 2, the p-values are below 0.0001 for Gemma4 and Qwen2.5:72b, 0.10 for Llama3.1:70b, 0.043 for Llama3.3:70b and 0.045 for Llama4 (not corrected for multiple tests).

\textbf{Inspection of the }\textbf{E}\textbf{xamples.} For each draw, we list the 10 examples with their key features and their typicality, defined as the percentile of the distance to the class median among the pool flows, and we label every test flow with the label of its nearest example, using the same log1p-transformed and standardised features as in retrieval mode. This proxy does not involve an LLM. In the pool, the typical DoS/DDoS flow lasts 83.5 s on port 80, with 5 packets in each direction and about 11,595 bytes in the backward direction, whereas a typical Normal flow lasts 31 ms with 2 packets in each direction. Table~\ref{tab:TableE3} shows that the nearest-example proxy reproduces this pattern. The share of DoS/DDoS flows that the nearest example labels as Attack is 0.930 in the original draw and 0.975 in seed 1, but 0.402 in seed 2, and the proxy accuracy falls from 0.747 and 0.725 to 0.629.

\begin{table}[H]\centering\footnotesize
\caption{Nearest-example proxy; the share of DoS/DDoS flows labeled as Attack by the nearest example falls from 0.93 and 0.975 to 0.402 in seed 2}\label{tab:TableE3}
\begin{tabular}{>{\raggedright\arraybackslash}p{\dimexpr(\linewidth-8\tabcolsep)*349/1000\relax}>{\raggedright\arraybackslash}p{\dimexpr(\linewidth-8\tabcolsep)*279/1000\relax}>{\raggedright\arraybackslash}p{\dimexpr(\linewidth-8\tabcolsep)*186/1000\relax}>{\raggedright\arraybackslash}p{\dimexpr(\linewidth-8\tabcolsep)*186/1000\relax}}
\toprule
Share of test flows the nearest example labels Attack & Original & Seed 1 & Seed 2 \\
\midrule
DoS/DDoS & 0.930 & 0.975 & 0.402 \\
Brute Force & 0.654 & 0.731 & 1.000 \\
Web Attack & 1.000 & 1.000 & 0.000 \\
Botnet ARES & 0.929 & 0.643 & 0.500 \\
Normal (false alarms) & 0.424 & 0.490 & 0.458 \\
Proxy accuracy & 0.747 & 0.725 & 0.629 \\
\bottomrule
\end{tabular}
\end{table}

In seed 2, the Normal example 704 lasts 76 s on port 80 with 11,607 bytes in the backward direction (the typical DoS/DDoS shape) and is the nearest example for 114 of the 119 DoS/DDoS flows that the proxy misses, whereas the DoS/DDoS example 32932 lasts 5 microseconds with 2 forward packets and no backward packets, which is closest to the PortScan median (83rd percentile). The Web Attack example of seed 2 is also scan-like. In seed 1, the DoS/DDoS example 45589 is typical (27th percentile). In the original draw, the DoS/DDoS example 42054 (4 microseconds, 3 forward packets and no backward packets) and the Normal example 12681 are almost identical in shape and differ only in the destination port, yet the proxy still reaches 0.93 on DoS/DDoS. The proxy does not explain the 57 DoS/DDoS flows detected by Gemma4 in the original draw or the changes in the false-alarm rates. The evidence is correlational, since it rests on three draws and a one-nearest-neighbour proxy, and no experiment changed the examples one at a time.

\section{Failed-request probe}\label{app:G}
Requests that return an empty answer without an error are not retried and count as wrong for every model. The fail rates of the finished runs are 4.8\% for Qwen3:4b in zero-shot mode (48 flows, of which 47 returned an empty reply and 1 could not be parsed), 2.2\% for Qwen3:4b in few-shot mode, 0.4\% for Qwen3:4b in retrieval mode, 1.4\%, 2.5\% and 2.8\% for Qwen3:30b in retrieval, few-shot and zero-shot mode, 0.9\%, 0.3\% and 0.2\% for Qwen3:1.7b in zero-shot, few-shot and retrieval mode, and small rates for a few other reasoning-model runs. Every non-reasoning model has a fail rate of 0\% in every mode on the machine that ran these models, and none of the 2,100 requests of the controlled latency run failed.

We reran the 74 failed Qwen3:4b requests with a limit of 16,384 tokens, which is twice the original limit. All 74 requests returned an answer, and accuracy changed from 0.940 to 0.944 in retrieval mode, from 0.586 to 0.598 in few-shot mode and from 0.588 to 0.609 in zero-shot mode. The recovered requests took 13 to 76 s (median 32 s), which is within the range of ordinary requests of this model, so we cannot tell whether they had reached the original limit. Because 47 of the 48 failures in the zero-shot run were empty replies and all 74 requests succeeded on the rerun, transient empty replies of the service are a more likely explanation than the token limit, although this cannot be verified because the result files do not store token counts.

\section{Label-noise check}\label{app:H}
Four Normal flows (indices 6677, 13929, 16117 and 18253, which are 0.8\% of the Normal test flows) are misclassified by all 21 models in retrieval mode, and the random forest is also wrong on flows 6677, 16117 and 18253. No other flow in the dataset has identical feature values, so we find no direct evidence of conflicting labels. Table~\ref{tab:TableH1} shows that the four flows share a common pattern: for each of them at least five of the eight nearest labeled flows belong to the other class, and three of the four have a backward volume of about 11,600 bytes, which equals the DoS/DDoS median.

\begin{table}[h]\centering\footnotesize
\caption{The four flows that every model misclassifies in retrieval mode; at least five of the eight nearest labeled flows of each flow belong to the other class}\label{tab:TableH1}
\begin{tabular}{>{\raggedright\arraybackslash}p{\dimexpr(\linewidth-6\tabcolsep)*171/1000\relax}>{\raggedright\arraybackslash}p{\dimexpr(\linewidth-6\tabcolsep)*306/1000\relax}>{\raggedright\arraybackslash}p{\dimexpr(\linewidth-6\tabcolsep)*523/1000\relax}}
\toprule
Flow & Nearest pool flows & What the flow looks like \\
\midrule
6677 & 8 of 8 PortScan (distance 0.02 to 0.07) & 50 microseconds, 1 packet each way, 2 bytes forward, port 1524; matches the PortScan medians (48 microseconds, 1 packet, 2 bytes) \\
13929 & 5 of 8 DoS/DDoS & port 80, 3 packets forward, 4 to 6 back, about 11,600 bytes backward \\
16117 & 7 of 8 DoS/DDoS & same shape; 3.88e4 microseconds, about 230 packets/s \\
18253 & 7 of 8 DoS/DDoS & near twin of 16117 (3.95e4 microseconds), the same neighbours \\
\bottomrule
\end{tabular}
\end{table}

The backward volume of the last three flows (about 11,600 bytes) equals the DoS/DDoS median (1.16e4 bytes against 136 for Normal flows), so they are probably legitimate page fetches whose shape resembles the requests of the DoS tool, and flows 16117 and 18253 are effectively one hard case that is counted twice. Flow 6677 is the most doubtful: it is either mislabeled or a benign probe that cannot be distinguished from a scan. We kept all four flows in the test set because removing them after seeing the results would introduce selection bias. 

\section{Prompts}\label{app:I}
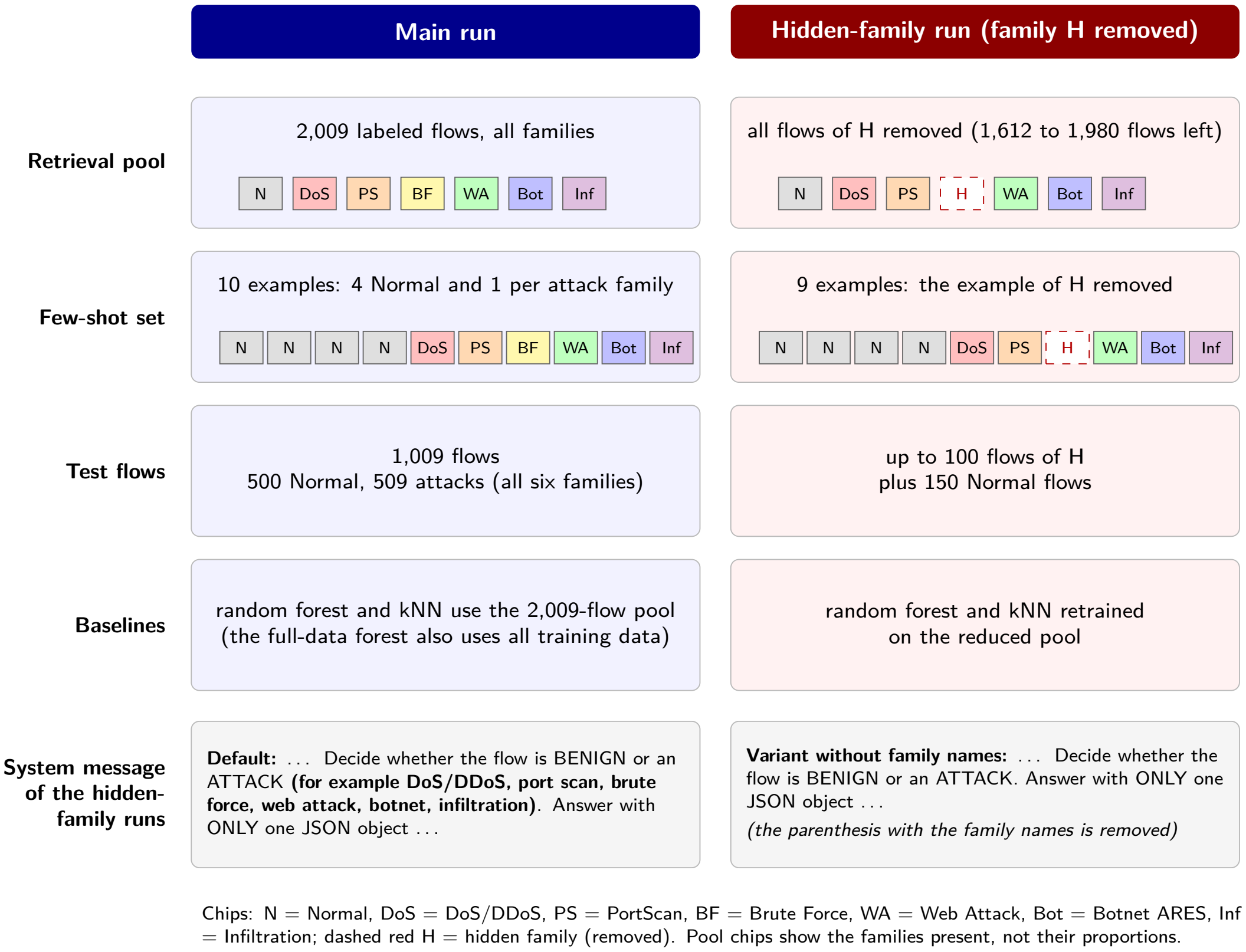
\begin{figure}[!t]
\centering
\resizebox{0.86\linewidth}{!}{%
\begin{tikzpicture}[x=1cm,y=1cm,font=\sffamily\fontsize{8}{9.5}\selectfont,
 box/.style={draw=gray!55,rounded corners=3pt,minimum width=6.6cm,minimum height=1.7cm,align=center,inner sep=3pt},
 head/.style={rounded corners=3pt,fill=blue!55!black,text=white,minimum width=6.6cm,minimum height=0.7cm,align=center,font=\sffamily\bfseries\fontsize{9}{11}\selectfont},
 rowlab/.style={align=right,anchor=east,font=\sffamily\bfseries\fontsize{8}{9.5}\selectfont},
 chip/.style={draw=black!60,minimum width=0.56cm,minimum height=0.42cm,inner sep=0pt,font=\sffamily\fontsize{6}{7}\selectfont},
 hid/.style={chip,dashed,draw=red!70!black,text=red!70!black,fill=white}]
\node[head] at (6.4,9.5) {Main run};
\node[head,fill=red!55!black] at (13.4,9.5) {Hidden-family run (family H removed)};
\node[rowlab] at (2.9,7.8) {Retrieval pool};
\node[rowlab] at (2.9,5.8) {Few-shot set};
\node[rowlab] at (2.9,3.8) {Test flows};
\node[rowlab] at (2.9,1.8) {Baselines};
\node[rowlab] at (2.9,-0.4) {System message\\of the hidden-\\family runs};
\foreach \y in {7.8,5.8,3.8,1.8} {\node[box,fill=blue!5] at (6.4,\y) {};\node[box,fill=red!5] at (13.4,\y) {};}
\node at (6.4,8.2) {2,009 labeled flows, all families};
\node at (13.4,8.2) {all flows of H removed (1,612 to 1,980 flows left)};
\foreach \i/\c/\l in {0/gray!25/N,1/red!25/DoS,2/orange!30/PS,3/yellow!40/BF,4/green!25/WA,5/blue!25/Bot,6/violet!25/Inf} {
  \node[chip,fill=\c] at ({4.0+0.7*\i},7.4) {\l};
  \ifnum\i=3 \node[hid] at ({11.0+0.7*\i},7.4) {H};\else \node[chip,fill=\c] at ({11.0+0.7*\i},7.4) {\l};\fi}
\node at (6.4,6.2) {10 examples: 4 Normal and 1 per attack family};
\node at (13.4,6.2) {9 examples: the example of H removed};
\foreach \i/\c/\l in {0/gray!25/N,1/gray!25/N,2/gray!25/N,3/gray!25/N,4/red!25/DoS,5/orange!30/PS,6/yellow!40/BF,7/green!25/WA,8/blue!25/Bot,9/violet!25/Inf} {
  \node[chip,fill=\c] at ({3.75+0.62*\i},5.4) {\l};
  \ifnum\i=6 \node[hid] at ({10.75+0.62*\i},5.4) {H};\else \node[chip,fill=\c] at ({10.75+0.62*\i},5.4) {\l};\fi}
\node[align=center] at (6.4,3.8) {1,009 flows\\500 Normal, 509 attacks (all six families)};
\node[align=center] at (13.4,3.8) {up to 100 flows of H\\plus 150 Normal flows};
\node[align=center] at (6.4,1.8) {random forest and kNN use the 2,009-flow pool\\(the full-data forest also uses all training data)};
\node[align=center] at (13.4,1.8) {random forest and kNN retrained\\on the reduced pool};
\node[box,fill=gray!8,minimum height=1.9cm,text width=6.2cm,align=left,font=\sffamily\fontsize{7}{8.5}\selectfont] at (6.4,-0.4) {\textbf{Default:} \ldots{} Decide whether the flow is BENIGN or an ATTACK \textbf{(for example DoS/DDoS, port scan, brute force, web attack, botnet, infiltration)}. Answer with ONLY one JSON object \ldots};
\node[box,fill=gray!8,minimum height=1.9cm,text width=6.2cm,align=left,font=\sffamily\fontsize{7}{8.5}\selectfont] at (13.4,-0.4) {\textbf{Variant without family names:} \ldots{} Decide whether the flow is BENIGN or an ATTACK. Answer with ONLY one JSON object \ldots\\[2pt]\textit{(the parenthesis with the family names is removed)}};
\node[align=left,text width=13.6cm,font=\sffamily\fontsize{7}{8.5}\selectfont,anchor=north west] at (3.1,-1.7) {Chips: N = Normal, DoS = DoS/DDoS, PS = PortScan, BF = Brute Force, WA = Web Attack, Bot = Botnet ARES, Inf = Infiltration; dashed red H = hidden family (removed). Pool chips show the families present, not their proportions.};
\end{tikzpicture}}
\caption{Hidden-family (leave-one-family-out) runs compared with the main run. For a hidden family H, all flows of H leave the retrieval pool and the few-shot set (10 examples become 9), the test flows are H plus 150 Normal flows, and the baselines are retrained on the reduced pool. The system message is unchanged and names the attack families generically; in the variant without family names, the parenthesis is removed. All calls use temperature 0 and seed 0.}
\label{fig:hidden}
\end{figure}

The prompts of the zero-shot, few-shot and retrieval modes, including examples of the full message list, are given in Section~\ref{sec:3.3}. This appendix describes the variant of the prompts that is used in the leave-one-attack-family-out experiments. Figure~\ref{fig:hidden} illustrates the setup.

\textbf{Hidden }\textbf{F}\textbf{amily.} In the leave-one-family-out runs, the few-shot set loses the example of the hidden family (9 pairs remain) and the retrieval pool loses all flows of that family; the test flows are the hidden family and 150 Normal flows. The system message is unchanged and therefore still names the attack families generically. In the variant without family names, the parenthesis ``(for example DoS/DDoS, port scan, brute force, web attack, botnet, infiltration)'' is removed from the system message. All calls use temperature 0 and seed 0.

\end{document}